\documentclass[a4paper, amsfonts, superscriptaddress, amssymb, amsmath, reprint, showkeys, nofootinbib, twoside]{revtex4-1}

\usepackage[english]{babel}
\usepackage[utf8]{inputenc}
\usepackage{comment}
\usepackage[colorinlistoftodos, color=green!40, prependcaption]{todonotes}
\usepackage{amsthm}
\usepackage{mathtools}
\usepackage{physics}
\usepackage{xcolor}
\usepackage{graphicx}
\usepackage[left=23mm,right=13mm,top=35mm,columnsep=15pt]{geometry} 
\usepackage{adjustbox}
\usepackage{placeins}
\usepackage[T1]{fontenc}
\usepackage{lipsum}
\usepackage{csquotes}
\usepackage[pdftex, pdftitle={Article}, pdfauthor={Author}]{hyperref} 
\begin{document}
\title{Emergence and Integration in Coupled Physiological Systems: A Non-Negative Information Decomposition Framework}

%\author{Luca Faes}
 %   \email[Correspondence email address: ]{luca.faes@unipa.it}% Your name
  %  \affiliation{Department of Engineering, University of Palermo, Palermo, Italy}
   % \affiliation{Faculty of Technical Sciences, University of Novi Sad, Serbia}
%\author{Laura Sparacino}
 %   \affiliation{Department of Engineering, University of Palermo, Palermo, Italy}
%\author{Sebastiano Stramaglia}
%    \affiliation{University of Bari Aldo Moro and Istituto Nazionale
%di Fisica Nucleare, Sezione di Bari, Italy}

\author{I. Franzone}
\affiliation{Dipartimento di Ingegneria, Universitá di Palermo, Italy}
\author{V. R. Vergara}
\affiliation{Dipartimento di Ingegneria, Universitá di Palermo, Italy}
\author{S. Spaccaforno}
\affiliation{Dipartimento di Ingegneria, Universitá di Palermo, Italy}
\affiliation{Istituto di Sistemi e Tecnologie Industriali Intelligenti per il Manifatturiero Avanzato, Consiglio Nazionale Ricerche, Milan, Italy}
\author{Y. Antonacci}
\affiliation{Dipartimento di Ingegneria, Universitá di Palermo, Italy}
\author{L. Faes}
\affiliation{Dipartimento di Ingegneria, Universitá di Palermo, Italy}
\affiliation{Faculty of Technical Sciences, University of Novi Sad, Serbia}

\date{\today} % Leave empty to omit a date

%\maketitle
\begin{abstract}
Quantifying interactions among physiological processes is essential to understanding how complex biological systems coordinate their dynamics and respond to external perturbations. Information-theoretic measures of integration and emergence offer complementary perspectives on collective behavior, yet their standard formulations can be affected by redundant information, potentially leading to negative values and limiting interpretability. In this work, we develop a unified framework to quantify integrated information (II) and emergent information (EI) through partial information decomposition (PID) and integrated information decomposition ($\Phi$ID). In particular, we derive a relationship expressing II as the sum of EI and two information terms derived from $\Phi$ID, information transfer and upward causation. Moreover, to address the occurrence of negative $\Phi$ID atoms, we introduce a constrained optimization procedure that enforces their non-negativity while preserving selected consistency conditions. The framework is implemented for linear Gaussian systems through the identification of restricted autoregressive models derived from a full representation. Its behavior is first investigated through simulations of bivariate systems with controlled interaction structures and a physiologically inspired model of cardiovascular and cardiorespiratory dynamics. Finally, the framework is applied to short-term variability of heart period, systolic arterial pressure, and respiration recorded in healthy subjects at rest and during postural and mental stress. Simulations demonstrate how the refined II and EI measures disentangle synergistic and redundant contributions, while optimization can substantially modify the resulting decomposition, particularly emergence. In the physiological application, II and EI exhibit distinct modulations across conditions, which differ between cardiovascular and cardiorespiratory dynamics and depend on the decomposition adopted. These findings highlight the potential of information-theoretic approaches in biomedical signal processing to provide deeper insights into the collective dynamics and interaction mechanisms of physiological systems.

\end{abstract}
\maketitle
\section{Introduction}
Collective phenomena in dynamical systems arise from the coordinated behavior of interacting components and cannot be fully understood by examining the individual units in isolation. Such phenomena are central to several challenging questions in the biomedical sciences, where they have been extensively investigated in fields ranging from neuroscience to physiology \cite{tononi2016integrated,mediano2022greater}. Emergence is broadly understood as a macroscopic property of a system of interacting elements that is not a property of the individual microscopic elements themselves \cite{barnett2023dynamical}. Similarly, integration can be regarded as a macroscopic property describing the functional coherence of a system as a whole \citep{barrett2011practical}. Although these concepts have been the subject of long-standing debate, including distinctions between strong and weak emergence and integration \cite{gibb2019routledge,mediano2022strength}, a more pragmatic perspective has motivated the development of quantitative approaches capable of characterizing them in real dynamical systems.

Among these approaches, information theory provides a principled framework to quantify how collective system behavior relates to the information available from its constituent parts. In particular, information-theoretic formulations describe integration and emergence in terms of the predictive information (PI) of a dynamical network, which quantifies the information that the past state of a multivariate process provides about its present state \cite{bialek2001predictability}. According to the theory of integrated information, a dynamical system integrates information when the information generated by the system as a whole exceeds the sum of the information generated independently by its constituent parts \cite{mediano2018measuring}. In a complementary perspective, the theory of emergence characterizes the capacity of a system to exhibit collective behavior when its whole present state can be better predicted from the joint dynamics of its components than from the individual dynamics considered separately \cite{rosas2020reconciling}. 
These two concepts have been operationalized through whole-minus-sum (WMS) measures of integrated information (II) and emergent information (EI) \cite{mediano2018measuring,rosas2020reconciling}, which compare the PI of the whole system with information quantities associated with its constituent parts, albeit defined differently. Specifically, WMS-II compares the PI of the joint system with the sum of the information storage of its individual components, quantifying the excess predictive information associated with their joint dynamics. Conversely, WMS-EI compares the PI of the whole system with the sum of the information that the past of each individual component provides about the present state of the whole system, thereby capturing the predictive contribution arising from considering the components collectively. %Thus, II and EI offer complementary perspectives on collective dynamics, respectively focusing on the information generated by the joint system beyond that stored in its parts and on the predictive advantage afforded by their collective consideration.

Despite their simplicity and computational convenience, WMS measures present important limitations. In particular, they do not explicitly distinguish the different informational contributions underlying their values, and may assume negative values \cite{mediano2018measuring,faes2025predictive}. This behavior is related to the fact that the information provided by individual components can overlap, so that redundant contributions are counted multiple times in the sum, which may therefore exceed the information associated with the whole system. Consequently, negative WMS values do not necessarily indicate the absence of collective dynamics, but may instead reflect the prevalence of redundant over synergistic information.
To overcome this limitation, information decomposition tools able to disentangle redundancy from synergy, such as the partial information decomposition (PID) \cite{williams2010nonnegative} and the integrated information decomposition ($\Phi$ID) \cite{mediano2025toward} have been proposed for the quantification of emergent and integrated information.
Specifically, the application of PID to dynamic systems has been employed to refine the quantification of EI by considering the present state of the whole system as the target and the past states of its individual components as sources \cite{rosas2020reconciling,faes2025predictive}. This formulation allows EI to be assessed as the synergistic information jointly provided the  by the past of the system' components to its present state, separating it from the redundant information that contributes negatively to the corresponding WMS measure. 
Furthermore, $\Phi$ID extends PID to multiple target variables allowing a fine-grained description of how information is shared between multiple past and present variables in a dynamic system. As such, it allows the derivation of a refined measure of II obtained by excluding the double-redundant contribution that biases the corresponding WMS measure \cite{mediano2025toward,mediano2022integrated}. Together, PID and $\Phi$ID thus provide a common framework for interpreting emergence and integration in terms of the informational mechanisms underlying collective dynamics.

Nevertheless, these decomposition approaches do not fully solve the problem of interpretability. While PID implementations can be constructed to yield non-negative information atoms, this property does not necessarily extend to $\Phi$ID: because of the more complex structure of the inherent decomposition, negative information atoms may arise even when the underlying PID is non-negative \cite{mediano2025toward}. Such negative contributions can affect the interpretation of the derived measures, including II and EI. Moreover, although $\Phi$ID provides a formal basis for relating integration and emergence, the mutual relationship between II and EI and their comparative behavior in relation to the mechanisms underlying the system dynamics have not yet been fully characterized. In particular, it remains to be established how the different formulations of these measures behave in systems with known interaction structures, and to what extent their interpretation is affected by redundancy and by the occurrence of negative information atoms.

The present study aims to address these gaps by developing a unified information-theoretic framework for the analysis of integration and emergence in dynamical networks. First, we bring together the WMS, PID-based, and $\Phi$ID-based formulations of II and EI, clarifying their relationships and expressing the refined measure of integration as the sum of emergent information, information transfer, and upward causation. This relationship provides a unified interpretation of the distinct informational contributions underlying collective dynamics. Second, to improve the interpretability of the $\Phi$ID decomposition, we introduce a constrained optimization procedure that enforces non-negativity of all information atoms while preserving selected consistency conditions. Third, we develop a data-efficient computational framework for linear Gaussian systems, based on the identification of restricted autoregressive models derived from a common full VAR representation. This approach facilitates the estimation of the required information quantities from finite time, relatively short series and supports the application of the proposed measures to physiological recordings. Exploiting the exact computation valid for linear systems, the proposed framework is investigated through simulations of bivariate dynamical systems with controlled interaction structures, allowing us to assess how integration and emergence depend on internal dynamics, causal coupling, and correlated external inputs.

Then, to explore the potential of the proposed framework to characterize collective dynamics in a physiologically relevant application, we considered cardiovascular (CV) and cardiorespiratory (CR) interactions,which arise from the interplay of several regulatory mechanisms. These include the baroreflex, which mediates feedback regulation between systolic arterial pressure (SAP) and heart period (HP), respiratory sinus arrhythmia (RSA), which describes the influence of respiration (RESP) on HP, and mechanical effects through which changes in HP affect AP variability \cite{cohen2002short,toska1993respiration,triedman1994blood,cooke1999human}. 
Although CV and CR interactions have been extensively investigated using pairwise and higher-order information-theoretic measures \cite{porta2000information,faes2011information,javorka2017basic,castiglioni2023sample,mijatovic2025network}, the complementary perspectives of integration and emergence have received comparatively less attention. Their joint analysis may provide new insights into how physiological systems coordinate their dynamics and reorganize their interactions in response to different stressors.

Accordingly, we evaluated the proposed framework in a physiologically inspired simulation reproducing the main oscillations and interactions commonly observed in HP, SAP and RESP dynamics, and then applied it to short-term variability series of HP, SAP, and RESP recorded from healthy subjects during supine rest, head-up tilt, and mental arithmetic conditions. By comparing the original WMS measures with their PID- and $\Phi$ID-based refinements, and by assessing the effect of the proposed non-negativity optimization, we investigated how integrated and emergent information characterize the organization of physiological interactions and their modulation across different conditions.

\section{Methods} \label{Methods}
\begin{figure}
    \centering
    \includegraphics[width=\linewidth]{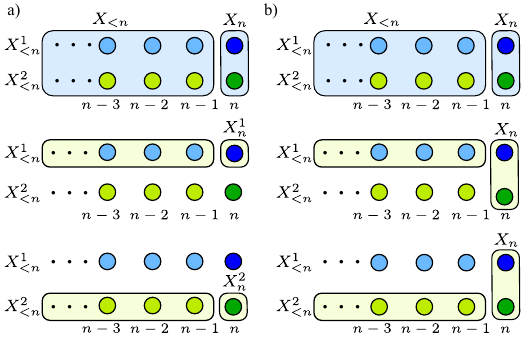}
    \caption{Schematic of the random variables collected from a bivariate random process $X=\{X^1,X^2\}$ ($X^1$, blue circles; $X^2$, green circles) to compute the "whole" (cyan shades) and "sum" (yellow shades) components of the whole-minus-sum (WMS) measures of integrated information (II, a) and emergent information (EI, b).}
    \label{Fig_schematic}
\end{figure}

Let us consider a bivariate system %$\mathcal{X}$
with dynamical activity described by the stationary random process $X = \{X^1,X^2\}$, and denote as $X_n = [X^1_n,X^2_n]^\intercal$ and $X_{<n} = [X^1_{<n},X^2_{<n}]^\intercal$ the vector random variables sampling the processes at the present time $n$ and at the past times $n-k$, $k>0$ (see Fig. \ref{Fig_schematic} for a graphical depiction). 
In the field of information dynamics, the total amount of information that is transferred through the processes from past to present is given by the predictive information (PI), denoted as $I(X_n;X_{<n})$ \cite{bialek2001predictability}, where $I(\cdot;\cdot)$ denotes the mutual information (MI) between two random variables. The PI represents an extension to vector processes of the information storage of the $i^{\mathrm{th}}$ scalar process, $I(X^i_n;X^i_{<n})$, $i \in \{1,2\}$ \cite{faes2025predictive}.

The PI can be dissected by means of decomposition strategies aimed at quantifying the so-called integrated information (II) and emergent information (EI) of the analyzed dynamic system.
Both EI and II reflect high-order interactions intended as collective interactions which drive the system evolution beyond what can be predicted  by considering the individual subsystems separately. The two measures are distinguished by a a subtle but crucial difference in how the subsystem contribution is quantified: II measures how much of the PI is explained by predicting separately the present state of each system from its own past (Fig. \ref{Fig_schematic}a), while EI measures how much of the PI is explained by predicting the present state of the whole system  from the past states of each system taken separately (Fig. \ref{Fig_schematic}b).

Taking this into account, in the following Sect. \ref{WMS_EMEINT} and \ref{PID_EMEINT} we consider the two main approaches that have been proposed to dissect the PI quantifying II and EI, i.e. methods grounded in Shannon information theory performing the so-called whole-minus-sum (WMS) decomposition, and methods applying more refined decompositions such as the partial information decomposition (PID, Sect. \ref{PID_EME}) and integrated information decomposition ($\Phi$ID, Sect. \ref{PHIID_INT}); an explicit relation between PI, II and EI is derived in Sect. \ref{EMEINT_CMP}. Then, in Sect. \ref{PHI_OPT} a refinement of $\Phi$ID is proposed to ensure non-negativity of all derived measures. Finally, Sect. \ref{VAR_EMEINT} introduces a data-efficient estimation approach for the practical computation of these measures based on linear vector autoregressive (VAR) models.

\subsection{Whole-Minus-Sum measures of Integration and Emergence} \label{WMS_EMEINT}
The WMS approach is a straightforward strategy to quantify II and EI in multivariate systems, based on the information-theoretic principle of comparing the information measured for the whole system with the sum of the corresponding quantities evaluated for its individual components. Although both measures originate from the same PI quantity, they differ in how the contributions of the individual components are considered.

%PI decomposition provides a framework to define terms that quantify the contribution of the past of each individual process to the present state of the system. To decompose the PI, the so-called whole-minus-sum (WMS) approach was introduced \cite{griffith2014quantifying}. This method follows a common principle in multivariate information-theoretic analysis, whereby information measures computed for the entire system are compared with the measures evaluated for its individual components. This frame allows the definition of different measures capturing the concept of integration or emergence, i.e. the Whole-Minus-Sum integrated information \cite{mediano2025toward} and the Whole-Minus-Sum measure of emergence \cite{timme2014synergy}. Both measures originate from the same PI quantity, but they diverge in how the roles of individual components are treated. Specifically, emergence emphasizes the influence of each individual component on the whole system state, whereas integration, accounting for the information storage, focuses on the temporal evolution of each component independently.

The WMS measure of integration, denoted by $\Phi_{\mathrm{WMS}}$, quantifies the excess information predicted by the whole system with respect to that predicted independently by its subsystems \cite{mediano2018measuring}. Accordingly, it can be defined comparing the PI of the joint process $X$ with the sum of the PIs of the individual processes $X^1$ and $X^2$ \cite{barrett2011practical}:
%Whole-Minus-Sum integrated information $\Phi_{WMS}$ quantifies the amount of information that is generated by the entire system beyond the information generated independently by its components \cite{oizumi2016measuring}. When the system is constituted by two parts, the $\Phi_{WMS}$ measure is obtained taking the difference between the predictive information of the overall bivariate process $\{X^1,X^2\}$ and the sum of the information stored in $X^1$ and in $X^2$ taken individually:
\begin{equation}
    \Phi_{\mathrm{WMS}}(X) \triangleq I(X_n;X_{<n})-\sum_{i=1}^2I(X^i_n;X^i_{<n}).
\label{PhiWMS}
\end{equation}
\begin{figure}
    \centering
    \includegraphics[width=\linewidth]{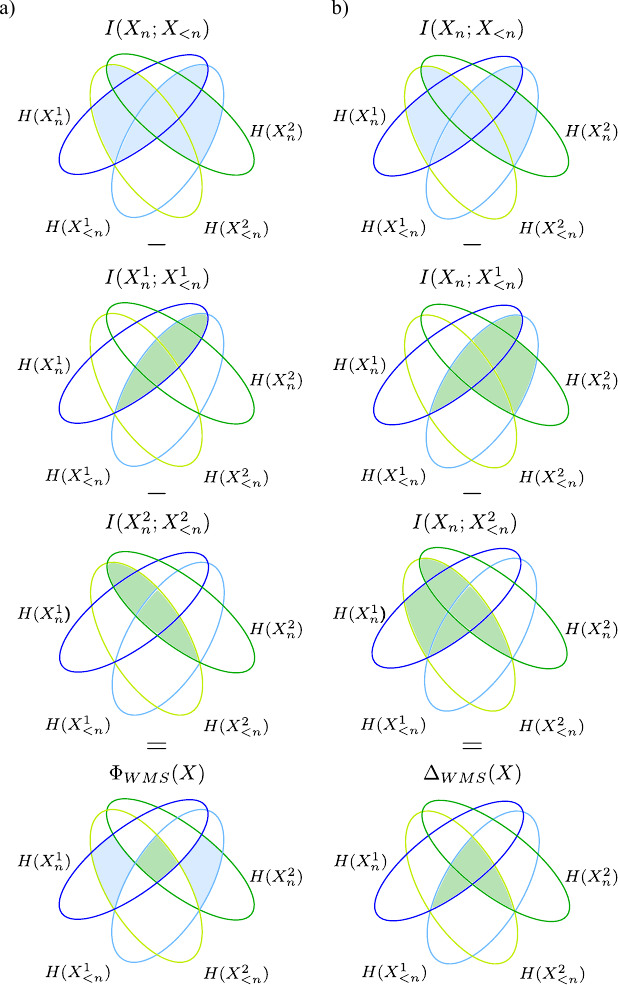}
    \caption{Venn diagram representation of the computation of the WMS measures of integrated information (a) and of emergent information (b). In each diagram, shaded areas represent an MI term ($I(\cdot;\cdot)$) or the resulting measure of II ($\Phi_{\mathrm{WMS}}$) or EI $\Delta_{\mathrm{WMS}}$, with cyan and green areas respectively summed and subtracted.}
    \label{Fig_Venn}
\end{figure}
This measure of II, whose formulation is depicted in Fig. \ref{Fig_Venn}a using Venn diagrams, quantifies how much the joint temporal evolution of the joint process differs, in terms of predictive information, from the independent evolution of its constituent processes. The measure is upper-bounded by the PI and vanishes when the two processes are independent. However, it is not necessarily non-negative, since the information stored by the individual processes may include redundant contributions to the PI, i.e., information about the present state of the whole system that is equally provided by both past processes.
%provides a measure of integrated information related to how good the system taken as a whole is in predicting its own evolution above and beyond its parts assessed in isolation. It is upper bounded by the PI, and is null if the parts are independent, as it can be deduced that no additional information is generated \cite{oizumi2016measuring}. However, its lower bound is not zero, because it quantifies also redundant contributions to the PI, i.e. contributions equally provided by $X^1_{<n}$ and $X^2_{<n}$ to $\{X^1_n, X^2_n\}$ \cite{mediano2025toward};
For example, when the two processes have undistinguishable dynamics (i.e., $X^1=X^2$) all the terms of (\ref{PhiWMS}) are the same and the WMS integrated information becomes $\Phi_{\mathrm{WMS}}(X)=  -I(X^1_n;X^1_{<n})= - I(X^2_n;X^2_{<n})$.

On the other hand, the WMS measure of emergence, denoted by $\Delta_{\mathrm{WMS}}$, reflects the balance between synergistic and redundant information contributions in the informational circuits linking the present state of the whole system to the past states of its individual components. For a bivariate process, it is defined as \cite{faes2025predictive}
%reflects the synergy/redundancy balance of the informational circuits linking target $X_n$ to the sources $X^i_{<n}$, and for a bivariate process can be defined as \cite{faes2025predictive}:
\begin{equation}     
\Delta_{\mathrm{WMS}}(X)\triangleq I(X_n;X_{<n}) - \sum_{i=1}^2 I(X_n;X^i_{<n}).%- I(X^1_n,X^2_n;X^2_{<n})
\label{DeltaWMS}
\end{equation}
The computation of the WMS measure (\ref{DeltaWMS}) is depicted in Fig. \ref{Fig_Venn}b.
Unlike II, which compares the PI of the joint process with the sum of the PIs fror the individual processes, the measure of EI (\ref{DeltaWMS}) compares the PI of the joint process with the sum of the information provided by the past of each individual process to the present state of the joint process. Accordingly, positive values of $\Delta_{\mathrm{WMS}}$ indicate a prevalence of synergistic information, whereby the joint past states provide information about the present state of the whole system that cannot be obtained from either past state individually. Conversely, negative values indicate a prevalence of redundant information, reflecting overlapping contributions of the individual past states to the prediction of the present system state.

%Similarly to $\Phi_{WMS}$, also $\Delta_{WMS}$ is upper-bounded by PI and can assume negative values in highly redundant systems.
Both WMS measures provide straightforward ways to quantify II and EI through conventional MI terms. However, they present some important limitations. In particular, they do not explicitly distinguish the different informational contributions underlying their values, and may assume negative values, which can hinder their interpretation. Crucially, negative values for WMS measures come from the fact that their formulation does not explicitly disentangle, and separately quantify, the synergistic and redundant contributions to the PI. This limitation motivates the use of more refined decomposition approaches to measure EI and II, which are introduced in the following section.

\subsection{Information Decomposition of Integration and Emergence} \label{PID_EMEINT}

\subsubsection{Measuring EI through Partial Information Decomposition} \label{PID_EME}

To obtain a more detailed characterization of emergent information, we consider the partial information decomposition (PID) of the predictive information \cite{faes2011information}. Specifically, we consider the present state of the whole system, $X_n=[X_n^1,X_n^2]^\intercal$, as the target variable, and the past states of the individual processes, $X_{<n}^1$ and $X_{<n}^2$, as the two source variables. The PID decomposes the information shared between the target and the two sources into four distinct contributions: unique information from each source, redundant information shared by the two sources, and synergistic information arising from their joint contribution.

\begin{figure}
    \centering
    \includegraphics[width=\linewidth]{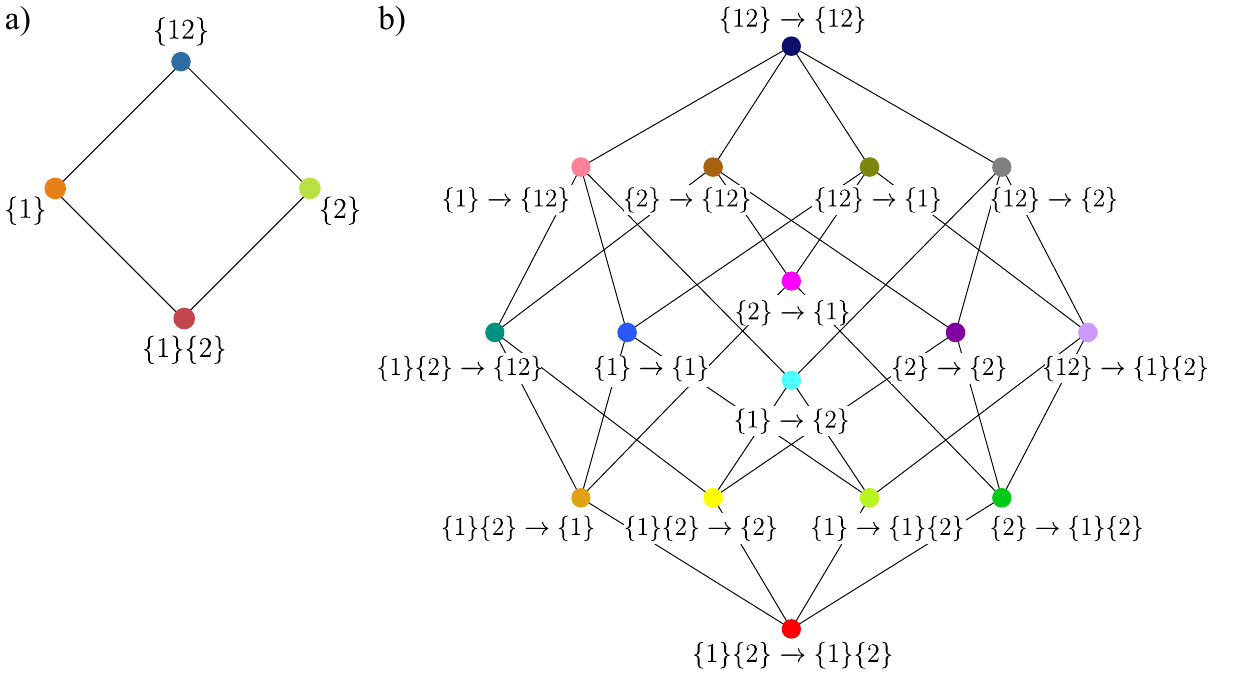}
    \caption{Lattice structures used to assess emergent and integrated information in bivariate systems: redundancy lattice for a two-source PID (a) and double-redundancy lattice for the bivariate $\Phi$ID (b).}
    \label{Fig_lattices}
\end{figure}

\begin{figure*}
    \centering
    \includegraphics[width=\textwidth]{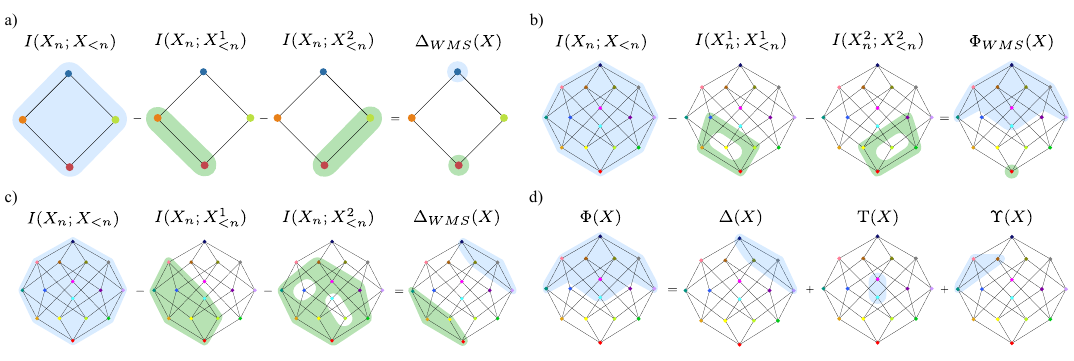}
    \caption{Graphical representation of the computation of emergent information (EI, $\Delta$), integrated information (II, $\Phi$) and related measures (information transfer (IT) $\textrm{T}$, upward causation (UC) $\Upsilon$) through information decomposition: (a) computation of the WMS and refined measures of EI based on PID; (b) computation of the WMS and refined measures of II based on $\Phi$ID; (c) computation of the WMS and refined measures of EI based on $\Phi$ID; (d) decomposition of II as the sum of EI, IT and UC.
    In (a-c), the WMS measures are obtained subtracting the information atoms highlighted in green from those highlighted in cyan, while taking only the information atoms highlighted in cyan yields the refined measures.
    }
    \label{Fig_Dec}
\end{figure*}

The PID is formally organized through a so-called redundancy lattice (Fig. \ref{Fig_lattices}a), whose elements represent the different combinations of sources considered individually or jointly; mathematically, these combinations constitute the set $\mathcal{A}$ of antichains of non-empty subsets of the source indices. %The information atoms associated with the lattice quantify the information specific to each element that is not accounted for by elements below it in the lattice.
For a system with two sources, $\mathcal{A}$ contains the antichains $\{1,2\}$, $\{1\}$, $\{2\}$, and $\{1\}\{2\}$, associated with four information atoms: the redundant information about the target that is identically provided by both sources, $I_{\delta}^{\{1\}\{2\}}$; the unique information provided to the target $X_n$ by each source %(either $X_{<n}^1$ or $X_{<n}^2$) 
that cannot be obtained from the other source, $I_{\delta}^{\{1\}}$ and $I_{\delta}^{\{2\}}$; and the synergistic information available only when the two sources are considered jointly, $I_{\delta}^{\{1,2\}}$.
With this notation, the PID applied to the PI expands it as
\begin{equation}   
I(X_n;X_{<n})=I_{\delta}^{\{1\}}+I_{\delta}^{\{2\}}+I_{\delta}^{\{1\}\{2\}}+I_{\delta}^{\{1,2\}}.
%+S(X_n;X_{<n}^1,X_{<n}^2),
\label{PID2}
\end{equation}   
In addition to the decomposition (\ref{PID2}), the so-called consistency equations of PID include two further relationships expressing the information shared between the target and each source individually as the sum of the unique and redundant contributions:
\begin{equation}   
\begin{aligned}
I(X_n;X_{<n}^1)&=I_{\delta}^{\{1\}}+I_{\delta}^{\{1\}\{2\}},\\
I(X_n;X_{<n}^2)&=I_{\delta}^{\{2\}}+I_{\delta}^{\{1\}\{2\}}.
\label{PID2con}
\end{aligned}
\end{equation}   
Crucially, while the PID is formulated through (\ref{PID2}) and (\ref{PID2con}), to solve the decomposition it is necessary to provide a fourth equation, which typically is the definition of the redundancy term $I_{\delta}^{\{1\}\{2\}}$; once redundancy is defined, the unique and synergistic components can be easily retrieved via (\ref{PID2}) and (\ref{PID2con}).

Elaborating (\ref{PID2}) and (\ref{PID2con}) it is easy to show that the balance between synergistic and redundant information corresponds to the WMS measure of EI defined in (2):
\begin{equation} 
\Delta_{\mathrm{WMS}}(X)=I_{\delta}^{\{1,2\}}-I_{\delta}^{\{1\}\{2\}}.
\end{equation} 
This expression, depicted in Fig. \ref{Fig_Dec}a, highlights that the WMS measure combines two distinct informational contributions into a single quantity; in particular, the negative contribution of redundant information explains why $\Delta_{\mathrm{WMS}}$ can assume negative values, indicating a prevalence of redundancy over synergy. However, while redundancy characterizes overlapping information provided by the individual sources, synergy represents the collective information that is available only when the sources are considered jointly. Therefore, a PID-based measure of emergence can be obtained considering only the synergistic atom. Accordingly, in agreement with \cite{rosas2020reconciling,faes2025predictive}, a PID-based EI measure is defined by adding back the redundancy term to the WMS-based measure:
\begin{equation}   
\Delta(X)\triangleq \Delta_{\mathrm{WMS}}(X)+I_{\delta}^{\{1\}\{2\}}=I_{\delta}^{\{1,2\}}.
\label{Delta}
\end{equation}   
For non-negative PID implementations, this definition provides a non-negative measure of the amount of information about the present state of the whole system that emerges from the joint consideration of the past states of its individual components. Unlike the WMS measure, the PID-based EI does not conflate synergistic and redundant contributions and therefore provides a more specific characterization of emergent behavior.

\subsubsection{Measuring II through Integrated Information Decomposition} \label{PHIID_INT}
While PID decomposes the information provided by multiple sources about a common target, the Integrated Information Decomposition ($\Phi$ID) extends this approach to characterize the informational relationships between multiple past and present variables \cite{mediano2025toward}. In particular, $\Phi$ID decomposes the PI of the analyzed bivariate system $X=\{X^1,X^2\}$ by considering combinations of the past and present states of the two processes arranged according to two PIDs: a PID identical to that described in the previous section, which is denoted as forward PID because it takes $X^1_{<n}$ and $X^2_{<n}$ as sources and $X_n$ as the target; and a so-called backward PID which takes $X^1_n$ and $X^2_n$ as sources and $X_{<n}$ as the target. Merging these two PIDs results in the $\Phi$ID, which is organized through a double-redundancy lattice constructed as the Cartesian product $\mathcal{A}\times\mathcal{A}$, where $\mathcal{A}$ denotes the set of antichains defined for the PID. 
%of non-empty subsets of the system components. For a bivariate system, $\mathcal{A}$ comprises four elements, corresponding to the two individual components, their joint combination, and the antichain containing the two components separately.
Consequently, the double-redundancy lattice contains 16 elements, or information atoms, denoted by $I_{\delta}^{\alpha\rightarrow\beta}$ Fig. \ref{Fig_lattices}b, where $\alpha,\beta\in\mathcal{A}$ identify, respectively, the combinations of past and present variables involved in each informational contribution.
Similarly to PID, the $\Phi$ID expresses the predictive information as the sum of all information atoms:
\begin{equation}
I(X_n;X_{<n})=
\sum_{\alpha,\beta\in\mathcal{A}}
I_{\delta}^{\alpha\rightarrow\beta}.
\tag{7}
\end{equation}
Each atom $I_{\delta}^{\alpha\rightarrow\beta}$ quantifies the information associated with the relationship between the past variables specified by $\alpha$ and the present variables specified by $\beta$, which is not already accounted for by elements lower in the double-redundancy lattice. More formally, the atoms are obtained from the corresponding double-redundancy function $I_{\cap}^{\alpha\rightarrow\beta}$ quantifying the information shared by the combinations of past and present variables specified by $\alpha$ and $\beta$. The double-redundancy is related to the information atoms as
\begin{equation}
I_{\cap}^{\alpha\rightarrow\beta}=\sum_{\substack{\alpha'\rightarrow\beta'\
\preceq \alpha\rightarrow\beta}}
I_{\delta}^{\alpha'\rightarrow\beta'},
\label{MobEQ}
\end{equation}
in a way such that inverting this relationship yields the recursive expression (Moebius inversion)
\begin{equation}
I_{\delta}^{\alpha\rightarrow\beta}=
I_{\cap}^{\alpha\rightarrow\beta}-
\sum_{\alpha'\rightarrow\beta'\prec\alpha\rightarrow\beta}
I_{\delta}^{\alpha'\rightarrow\beta'},
\label{RedMob}
\end{equation}
where the summation includes all elements strictly below $\alpha\rightarrow\beta$ in the lattice. Thus, similarly to PID, the $\Phi$ID is solved by defining the redundancy associated to the lower atom in the lattice, $I_{\cap}^{\{1\}\{2\}\rightarrow\{1\}\{2\}}$. Once this redundancy term is specified, the complete set of $\Phi$ID atoms can be obtained by iteratively applying (\ref{RedMob}).

The $\Phi$ID framework allows the WMS measure of integration (1) to be expressed as the sum of specific information atoms of the double-redundancy lattice \cite{mediano2025toward}:
\begin{equation}
{\color{black}
\begin{aligned}
\Phi_{\mathrm{WMS}}={}&
I_{\delta}^{\{1,2\}\rightarrow\{1,2\}}
+I_{\delta}^{\{1\}\rightarrow\{1,2\}}
+I_{\delta}^{\{2\}\rightarrow\{1,2\}}\\
&+I_{\delta}^{\{1,2\}\rightarrow\{1\}}
+I_{\delta}^{\{1,2\}\rightarrow\{2\}}
+I_{\delta}^{\{1,2\}\rightarrow\{1\}\{2\}}\\
&+I_{\delta}^{\{1\}\{2\}\rightarrow\{1,2\}}
+I_{\delta}^{\{1\}\rightarrow\{2\}}
+I_{\delta}^{\{2\}\rightarrow\{1\}}\\
&-I_{\delta}^{\{1\}\{2\}\rightarrow\{1\}\{2\}}.
\end{aligned}
}
\label{Phi_PhiID}
\end{equation}
This expression, depicted in Fig. \ref{Fig_Dec}b, shows that $\Phi_{\mathrm{WMS}}$ includes synergistic contributions and unique information transferred between the components, but subtracts the bottom atom of the $\Phi$ID lattice, which quantifies information redundant across both past and present components. In highly redundant systems, this negative contribution can lead to negative values of $\Phi_{\mathrm{WMS}}$. To address this limitation, a refined measure of II, denoted here by $\Phi$, is obtained by adding back the double-redundancy contribution \cite{mediano2022integrated,mediano2025toward}:
\begin{equation}
\Phi(X)\triangleq
\Phi_{\mathrm{WMS}}(X)
+
I_{\delta}^{\{1\}\{2\}\rightarrow\{1\}\{2\}}.
\label{Phi}
\end{equation}
The II measure (\ref{Phi}) quantifies the amount of information about the present state of the whole system that is obtained from its past states beyond the information that can be obtained considering the subsystems individually. Assuming non-negativity of the $\Phi$ID atoms, this measure of II is also non-negative because it removes the redundant information implicitly accounted for by the corresponding WMS measure.

\subsubsection{Relationship Between Integrated and Emergent Information} \label{EMEINT_CMP}

An important property of the $\Phi$ID framework is that it encompasses the standard PID as a special case, since the four information atoms of the latter can be obtained by appropriately aggregating the 16 $\Phi$ID atoms. Therefore, the information decomposition provided by $\Phi$ID allows both the conventional and the refined measures of integration and emergence introduced above to be expressed within a unified framework.
In particular, the refined measure of emergence $\Delta$, defined in (\ref{Delta}) as the synergistic information provided by the two past states about the present state of the whole system, can be expressed as the sum of four $\Phi$ID atoms:
\begin{equation}
\begin{aligned}
\Delta (X)&=
I_{\delta}^{\{1,2\}\rightarrow\{1,2\}}
+I_{\delta}^{\{1,2\}\rightarrow\{1\}}\\
&+I_{\delta}^{\{1,2\}\rightarrow\{2\}}
+I_{\delta}^{\{12\}\rightarrow\{1\}\{2\}};
\label{Delta_PhiID}
\end{aligned}
\end{equation}
the derivation is reported graphically in Fig. \ref{Fig_Dec}c, evidencing the four $\Phi$ID atoms that corresponds to the synergy atom of the forward PID.

Importantly, under the assumption that the $\Phi$ID atoms are non-negative, comparing (\ref{Phi_PhiID}) and (\ref{Phi}) with (\ref{Delta_PhiID}) reveals that the information-theoretic measure of integration subsumes that of emergence, i.e., $\Phi(X)\geq \Delta(X)$.
Moreover, the $\Phi$ID framework also reveals that the refined measure of II includes additional contributions beyond the refined measure of EI (Fig.\ref{Fig_Dec}d). Specifically, it can be expressed as the sum of $\Delta$ and two further terms, namely information transfer (IT) and upward causation (UC), defined respectively as
%\begin{subequations}
\begin{align}
\textrm{T}(X) &\triangleq I_{\delta}^{\{1\}\rightarrow\{2\}}
+ I_{\delta}^{\{2\}\rightarrow\{1\}},
\label{Transfer} \\
\Upsilon(X) &\triangleq
I_{\delta}^{\{1\}\{2\}\rightarrow\{1,2\}}
+I_{\delta}^{\{1\}\rightarrow\{1,2\}}%\\
+I_{\delta}^{\{2\}\rightarrow\{1,2\}}.
\label{Upward}
\end{align}
%\end{subequations}
According to $\Phi$ID atoms \cite{mediano2025toward}, the IT term quantifies the unique information moving from the past state of one process to the present state of the other process, whereas the UC term captures the synergistic information generated in the present state that originates from the unique and redundant information provided by individual processes in the past.

Considering (\ref{Phi}), (\ref{Delta_PhiID}), (\ref{Transfer}) and (\ref{Upward}), the refined measure of EI can be written as
\begin{equation}
\Phi(X)=\Delta(X)+\textrm{T}(X)+\Upsilon(X),
\end{equation}
which highlights how $\Phi$ID provides a common framework for describing the different information contributions underlying integration and emergence. In particular, while $\Delta(X)$ quantifies the synergistic contribution associated with the joint past of the two processes, $\textrm{T}(X)$ and $\Upsilon(X)$ account for additional forms of information sharing that contribute to the integrated dynamics of the system assessed by $\Phi(X)$.

\subsection{Optimization Strategy for Non-Negative $\Phi$ID Atoms}
\label{PHI_OPT}

The $\Phi$ID framework relies on the definition of a redundancy function, whose choice determines how shared information is quantified and, consequently, how the total PI is partitioned into redundant, unique, and synergistic contributions. Different redundancy functions can satisfy different sets of axioms, and some definitions guarantee non-negative atoms in the standard PID framework. However, this property does not necessarily extend to $\Phi$ID: due to the more complex structure of the double-redundancy lattice, non-negativity of the atoms is not ensured by the properties that suffice for the standard PID decomposition \cite{mediano2025toward}.

Negative $\Phi$ID atoms can hinder a straightforward interpretation of the information decomposition, particularly for measures like II and EI which have been criticized when they are not bounded between 0 and the PI \cite{mediano2018measuring,faes2025predictive}.
Here, to address this issue, %previous approaches have proposed correcting such atoms while adjusting the remaining contributions to preserve the consistency equations \textcolor{red}{[23]}. Following this rationale, here
we formulate a constrained optimization procedure which enforces non-negativity of the $\Phi$ID atoms while preserving selected redundancy values. The procedure identifies the minimum perturbation of the original atomic decomposition, modifying only those redundancy terms that are not constrained by the selected consistency conditions.

In the $\Phi$ID framework, the cumulative redundancy terms  $I_{\cap}^{\alpha\rightarrow\beta}$ are related to the information atoms through Moebius inversion on the double-redundancy lattice. Let $\mathbf{I}_{\delta}=[I_1,\ldots,I_{16}]^{\intercal}$ denote the vector of information atoms obtained from the original decomposition. We seek a corrected decomposition in which each atom is modified by an additive correction $\epsilon_i$, such that
\begin{equation}
\mathbf{I}^*_{\delta}=\mathbf{I}_{\delta}+\boldsymbol{\epsilon}
\label{eq15},
\end{equation}
where $\boldsymbol{\epsilon}=[\epsilon_1,\ldots,\epsilon_{16}]^{\intercal}$ is the vector of unknown corrections. The corrected cumulative redundancies may be then reconstructed from the corrected atoms according to the lattice decomposition.
To preserve the consistency conditions associated with selected redundancy terms, we partition the cumulative redundancies into fixed and free terms. The fixed terms are required to retain their original values, whereas the free terms are allowed to vary during the optimization.
Here, we impose consistency constrains on a total of ten atoms, specifically all the nine for which $I_{\cap}^{\alpha \rightarrow \beta} =I(X^\alpha;X^\beta)$, plus the first atom for which $I_{\cap}^{\{1\}\{2\} \rightarrow \{1\}\{2\}} =I_{\delta}^{\{1\}\{2\} \rightarrow \{1\}\{2\}}$.
For each fixed redundancy, the condition
$I_{\cap}^{\alpha\rightarrow\beta*}=I_{\cap}^{\alpha\rightarrow\beta}
$ must hold. Using the relation between cumulative redundancies and information atoms, this condition can be equivalently expressed as
\begin{equation}
\sum_{\alpha'\rightarrow\beta'\preceq\alpha\rightarrow\beta}
\epsilon^{\alpha'\rightarrow\beta'}=0,
\label{eq16}
\end{equation}
where the sum is extended to the corrections of all atoms placed in the double redundancy lattice at the same level or below the investigated one.
Then, collecting all equality constraints associated with the fixed redundancies yields a homogeneous linear system written in the form
$\mathbf{A}\boldsymbol{\epsilon}=\mathbf{0}$,
where $\mathbf{A}$ is the constraint matrix determined by the selected fixed redundancy terms. Since the number of unknown atom corrections exceed the number of independent consistency constraints, the resulting system can be underdetermined. Its solution can therefore be parameterized in terms of a set of independent variables $\mathbf{d}$, such that 
\begin{equation}
\boldsymbol{\epsilon}=\mathbf{M}\mathbf{d},
\label{eq18}
\end{equation}
where the columns of $\mathbf{M}$ form a basis for the null space of $\mathbf{A}$. Consequently, every admissible perturbation generated by $\mathbf{M}\mathbf{d}$ automatically satisfies the equality constraints associated with the fixed redundancies. Using (\ref{eq15}) and (\ref{eq18}), the corrected atoms can thus be expressed as $\mathbf{I}^*_{\delta}=\mathbf{I}_{\delta}+\mathbf{M}\mathbf{d}$, and the optimal perturbation is obtained by solving the quadratic optimization problem
\begin{equation}
\begin{aligned}
\min_{\mathbf{d}}
\qquad &
\|\mathbf{M}\mathbf{d}\|_2^2
\\
\textnormal{subject to}
\qquad &
 \mathbf{M}\mathbf{d}+\mathbf{I}_{\delta}\ge0,
\end{aligned}
\label{eq:optimization}
\end{equation}
which minimizes the overall correction of the atomic decomposition while enforcing the non-negativity of all $\Phi$ID atoms. The objective function therefore minimizes the deviation from the original redundancy assignment while satisfying the selected consistency constraints.

Before solving the optimization problem, its feasibility can be assessed using Farkas' lemma \cite{dinh2014farkas}, which determines whether the constraint system admits a solution. If no admissible perturbation exists, non-negativity cannot be achieved while simultaneously preserving the imposed consistency conditions. If a feasible solution exists, the optimization problem is solved and %the corrected atom vector is used to reconstruct the corresponding cumulative redundancies through Moebius inversion. Finally,
the corrected atoms are used to recompute the measures of integration, emergence, transfer, and upward causation defined in the previous sections.

It is worth noting that the described optimization modifies the original redundancy assignment and may therefore affect some properties of the initial $\Phi$ID decomposition \cite{mediano2025toward}. Enforcing non-negativity of all atoms guarantees the partial-order axiom, since cumulative redundancies are sums of non-negative atoms, but compatibility with the original single-target PID redundancy functions is not necessarily retained (formal proofs are in the Supplementary material, Sect. A); imposing additional constraints to preserve these redundancies was found to make the optimization infeasible. Nevertheless, preserving the MI quantities ensures that any Shannon information measure derived from them through chain rules, including information storage and transfer entropy, remains unchanged. Therefore, the proposed procedure guarantees non-negative atoms while preserving the selected consistency conditions and the Shannon information measures derived from them, but can alter the atoms of the original forward and backward PIDs.

%%%%%%%%%%%%%%%%%%%%%%%%%%%%%%%%
%%%%%%%%%%%%%%%%%%%%%%%%%%%%%%%%

\subsection{Practical computation} \label{VAR_EMEINT}

In this work, focusing on linear systems, we adopt a $\Phi$ID extension of Barrett's Minimum MI (MMI) PID \cite{barrett2015exploration} to define the double-redundancy function. Specifically, the redundancy associated with the bottom element of the lattice is defined as \cite{mediano2022integrated}
\begin{equation}
I_{\cap}^{\{1\}\{2\}\rightarrow\{1\}\{2\}}=\min_{i,j\in\{1,2\}}I(X_n^i;X_{<n}^j),
\label{RedMMI}
\end{equation}
thus identifying the minimum MI across all pairs of present and past individual components. The MMI principle is particularly suitable for Gaussian systems, as it subsumes several other redundancy definitions in this setting \cite{barrett2015exploration}. However, unlike the standard MMI PID, its extension to the $\Phi$ID framework does not guarantee that all information atoms are non-negative. The optimization procedure described in Section 2.3 is therefore applied to obtain a non-negative decomposition while preserving the prescribed consistency conditions.

The practical implementation of the measures of integration and emergence, as well as of transfer and upward causation, relies on the assumption that the observed bivariate process $X=\{X^1,X^2\}$ has zero mean and a joint Gaussian distribution. Under these assumptions, the statistical dependencies between present and past variables are fully characterized by the bivariate autoregressive (AR) representation of order $p$:
\begin{equation}
X_n=\sum_{k=1}^{p}A_kX_{n-k}+U_n,
\label{Var}
\end{equation}
where $A_k$ is a $2\times2$ coefficient matrix and $U_n$ is a zero-mean white-noise innovation process with covariance matrix $\Sigma_U$.
Starting from this full AR representation, restricted models can be identified to describe the dependence of a selected set of present variables on the past of another selected set of variables, following the graphical description of Fig. \ref{Fig_schematic} \cite{mijatovic2025network}. Specifically, for generic subsets $X^i,X^j\subseteq X$, with $i,j\in\{1,2,\{1,2\}\}$, the restricted model relating the present state of $X^i$ to the past state of $X^j$ is formulated as
\begin{equation}
X_n^i=\sum_{k=1}^{q}A_k^{i,j}X_{n-k}^j+W_n^{i,j},
\end{equation}
where $q$ is the restricted-model order, $A_k^{i,j}$ are the corresponding coefficient matrices, and $W_n^{i,j}$ is the innovation process, with covariance matrix $\Sigma_W^{i,j}$. These models provide the residual covariance matrices required to compute the MI terms defining the $\Phi$ID redundancies. Specifically, when $i=j=\{1,2\}$ the restricted model coincides with the full model (\ref{Var}); when $i=j\in\{1,2\}$, it describes the autonomous dynamics of an individual subsystem (univariate AR model); and when $i,j\in\{1,2\}$ and $i\neq j$, it describes the prediction of one subsystem from the past of the other (cross-prediction model). Models involving the joint process and an individual subsystem similarly describe the dependence of the joint present state on the past of that subsystem, or of an individual present state on the joint past.

The parameters of the restricted models can be derived from those of the full model through the two-step procedure described in \cite{mijatovic2025network}. First, the time-lagged covariance structure of the full process is obtained by solving the Yule–Walker equations associated with the full VAR model, which can be formulated as a discrete-time Lyapunov equation. Second, the resulting covariance matrices are reorganized to extract the covariance structure of the selected subprocesses and their lagged predictors. The coefficients and innovation covariance matrix of each restricted model are then obtained by solving the corresponding Yule–Walker equations. This approach derives all restricted models from the covariance structure of the same identified full model, rather than estimating each model independently from the corresponding subsets of the observed data. Since a subprocess of a VAR process generally has a moving-average component, the order of its exact restricted autoregressive representation may tend to infinity. In practice, a sufficiently high finite order $q$ is selected to capture the relevant decay of the time-lagged correlations \cite{mijatovic2025network}.

Once the restricted models have been identified, the MI between the present state of $X^i$ and the past state of $X^j$ can be computed from the covariance matrices of the corresponding Gaussian variables. In particular,
\begin{equation}
I(X_n^i;X_{<n}^j)=
\frac{1}{2}
\ln
\frac{\left|\Sigma_{X^i}\right|}
{\left|\Sigma_W^{i,j}\right|},
\end{equation}
where $\Sigma_{X^i}$ is the covariance matrix of the present state of $X^i$, $\Sigma_W^{i,j}$ is the innovation covariance matrix of the restricted model predicting $X_n^i$ from $X^j_{<n}$, and $|\cdot|$ denotes the matrix determinant. These MI quantities are used to evaluate the MMI double-redundancy function and, through the $\Phi$ID lattice relations, the cumulative redundancies and information atoms. The resulting atom values are then used to compute the measures of integration and emergence, transfer, and upward causation defined in the previous sections.

\section{Simulations}
In this section, we investigate the behavior of the proposed information-theoretic measures of integration and emergence in simulated dynamical systems with known interaction structures. The objective of the simulation is twofold:
%simulations are designed to pursue three complementary objectives. First, 
first, we compare the WMS measures with their PID- and $\Phi$ID-based refinements, examining how they characterize integration and emergence under different configurations of internal dynamics, causal coupling, and correlated external inputs; second, we assess the impact of redundancy and negative $\Phi$ID atoms on the resulting information measures, and evaluate how the proposed constrained optimization procedure affects the decomposition and the interpretation of its components. 
Moreover, a realistic simulation %reproducing the main interactions within the cardiovascular and cardiorespiratory systems 
which demonstrates the applicability of the framework to physiologically relevant dynamics is reported in the Supplementary Material of the article (Sect. B).
%we investigate the applicability of the framework to physiologically relevant dynamics, by considering a realistic simulation reproducing the main interactions within the cardiovascular and cardiorespiratory systems. The results of the realistic simulation are reported in the Supplementary Material of the work.

%The first simulation considers simple bivariate autoregressive systems with controlled interaction structures, allowing the behavior of the different measures and their decomposition terms to be related directly to the underlying generative mechanisms. The second simulation considers a trivariate model of heart period, systolic arterial pressure, and respiration, designed to reproduce relevant cardiovascular and cardiorespiratory interactions. Together, these simulations provide a controlled assessment of the proposed framework, from idealized dynamical configurations to a more realistic representation of physiological variability.

\begin{figure}
    \centering
    \includegraphics[width=\linewidth]{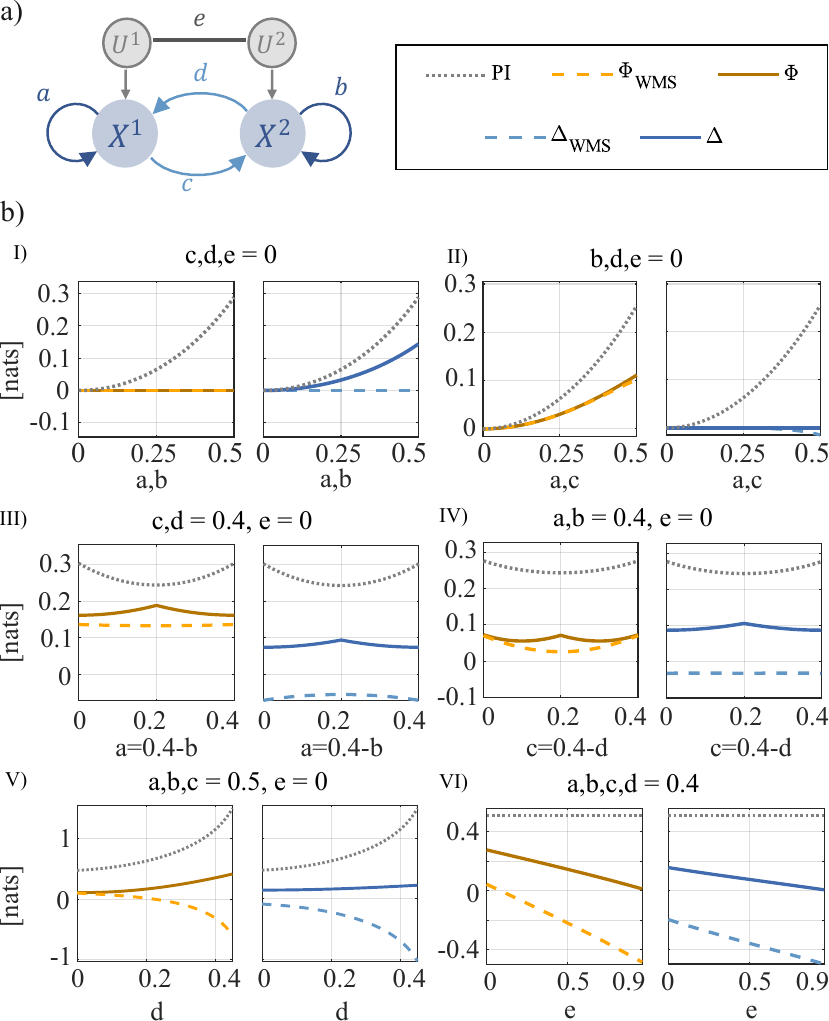}
    \caption{(a) Schematic of the self-dependencies and causal interactions in the simulated system of Eq. (\ref{simu1}). (b) Whole-minus-sum and PID/$\Phi$ID-based measures of integrated and emergent information computed at varying predefined parameters for the six configurations:i) independent systems with varying internal dynamics; ii) unidirectional coupling from $X^1$ to $X^2$; iii) fully connected systems with varying internal dynamics; iv) fully connected systems with varying causal coupling; v) fully connected systems with strong coupling; and vi) fully connected systems with correlated noise.}
    \label{fig_simu1.1}
\end{figure}

%\subsection{Bivariate AR systems}
In the simulation, we consider a bivariate AR model of order $p=1$, in which different regimes of dynamic interaction are set by varying the parameters governing the self-dependencies, causal interactions, and correlation between the driving noises:

\begin{equation}
\begin{split}
X_n^1 &= aX_{n-1}^1+dX_{n-1}^2+U_n^1,\\
X_n^2 &= bX_{n-1}^2+cX_{n-1}^1+U_n^2.
\end{split}
\label{simu1}
\end{equation}
Here, $U^1$ and $U^2$ are Gaussian white-noise processes with zero mean and unit variance, and correlation modulated by the parameter $e$. The dynamics of the processes $X^1$ and $X^2$ result from the coefficients $a$ and $b$, which modulate the self-dependencies, and from the coefficients $c$ and $d$, which modulate causal interactions, as shown in Fig. \ref{fig_simu1.1}a.
We considered six configurations in which some parameters are fixed while others are allowed to vary, reflecting different interaction scenarios: i) independent systems with varying internal dynamics ($c,d,e=0$, and $a,b \in [0,0.5]$); ii) unidirectional coupling from $X^1$ to $X^2$ ($b,d,e=0$), and ($a=c \in[0,0.5]$); iii) fully connected systems with varying internal dynamics ($c=d=0.4$, $e=0$, $a\in [0,0.4]$, $b=0.4-a$); iv) fully connected systems with varying causal coupling ($a,b=0.4$, $e=0$, $c \in[0,0.4]$, $d=0.4-c$); v) fully connected systems with strong coupling ($a,b,c=0.5$, $e=0$, $d\in[0,0.5]$); and vi) fully connected systems with correlated noise ($a,b,c,d=0.4$, $e\in[0,0.9]$).

Fig. \ref{fig_simu1.1}b reports the trends of the WMS measures of II and EI, and of their refined counterparts computed through information decomposition, across the six configurations.
The WMS integration measure, $\Phi_{\mathrm{WMS}}$, is primarily modulated by the strength of causal coupling between the two subsystems: it increases with coupling in the unidirectional and fully connected configurations (panels II, IV, V), whereas changes in internal dynamics alone have a more limited effect (panels I, III). The WMS emergence measure, $\Delta_{\mathrm{WMS}}$, instead remains close to zero or assumes negative values across several configurations. Under strong inter-process coupling or high noise correlation (panels V and VI), both WMS measures can decrease markedly and become negative. This behavior reflects the increasing contribution of redundancy, which can outweigh the synergistic information in the whole-minus-sum formulation.
When information decomposition is applied, the two contributions are disentangled, with the PID-based EI $\Delta$ and the $\Phi$ID-based II $\Phi$ eliciting the synergistic information contribution while discarding the redundant one. As a consequence, both measures become non-negative under the adopted redundancy definition. 
$\Phi$ is mainly modulated by causal coupling, increasing in the unidirectional and fully connected configurations, while $\Delta$ also varies with the internal dynamics, increasing in the independent configuration and in several fully connected configurations (panels I, III–V), and remaining null in the unidirectional configuration (panel II).
This indicates that synergistic information can arise even in relatively simple bivariate systems, and is not restricted to configurations with bidirectional coupling. In the configuration with correlated noise (panel VI), both refined measures decrease as the correlation between the driving noises increases, consistently with a reduction in the synergistic contribution when the two processes share increasingly correlated external inputs.

\begin{figure}
    \includegraphics[width=\linewidth]{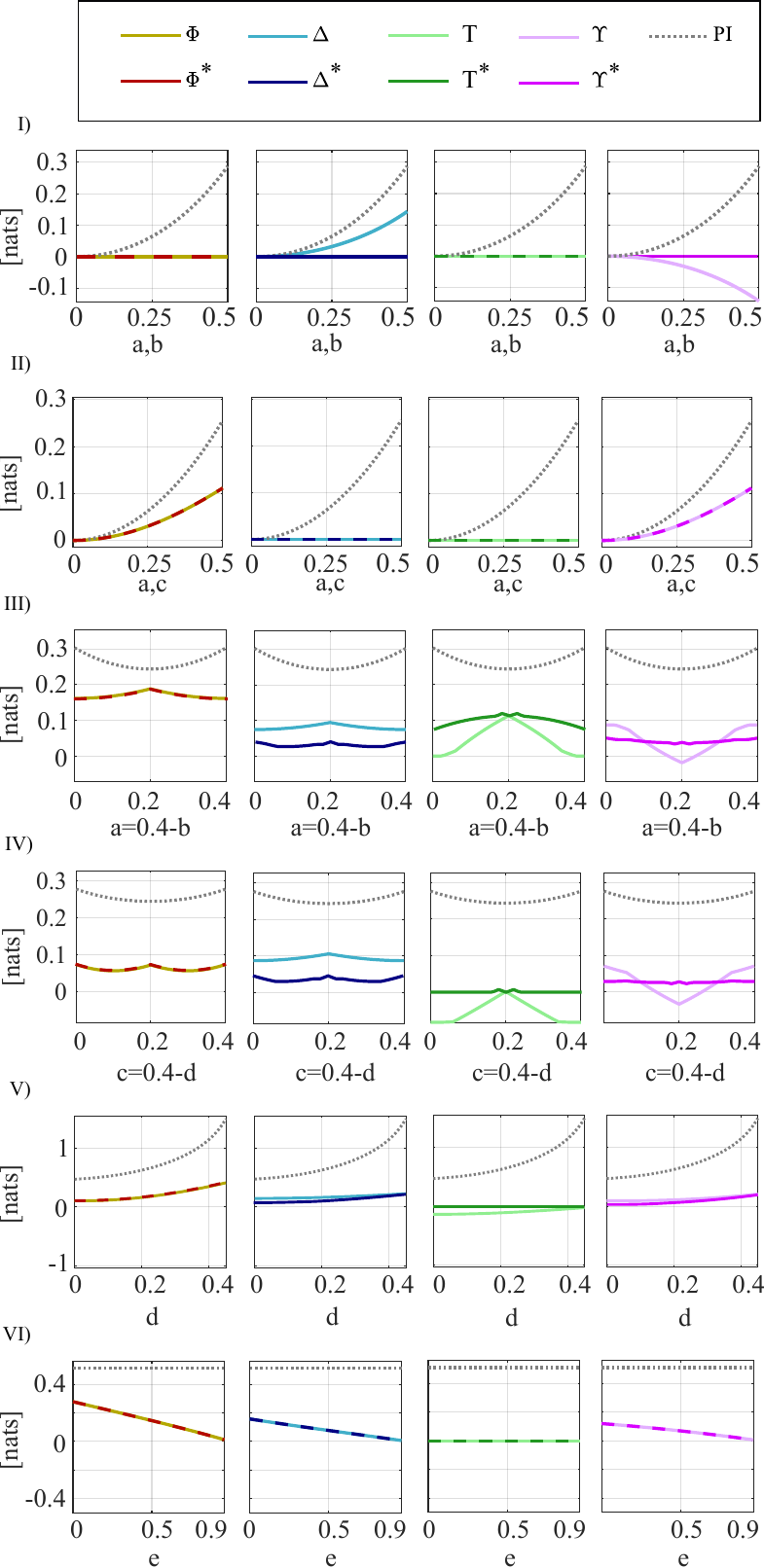}
    \caption{Refined measures of integration $\Phi$ and emergence $\Delta$, transfer \textrm{T} and upward causation $\Upsilon$, and corresponding measures $\Phi^*$, $\Delta^*$, $\textrm{T}^*$ and $\Upsilon^*$ based on the optimization procedure making all $\Phi$ID atoms non-negative, computed for the six simulation configurations described in Fig. \ref{fig_simu1.1}.}
    \label{fig_simu1.2}
\end{figure}

Fig. \ref{fig_simu1.2}
%\textcolor{red}{Figure 4} provides a complementary view of the refined II and EI measures, together with the transfer and upward causation components, before and after applying the optimization procedure to enforce non-negativity of all $\Phi$ID atoms.
further illustrates the relationship between the II and EI measures $\Phi$ and $\Delta$, through the IT and UC components $\textrm{T}$ and $\Upsilon$, and highlights the effects of the optimization procedure on these four quantities. Before optimization, $\textrm{T}$ and $\Upsilon$ exhibit different trends depending on the underlying configuration, and can assume negative values, complicating their interpretation. For example, in the independent configuration (panel I) the original decomposition yields a positive $\Delta$ that is balanced by a negative $\Upsilon$ so that $\Phi$ remains null, while after optimization all four quantities become null; this suggests that the EI in the original decomposition is associated with a negative contribution from UC, rather than with a non-zero synergistic contribution that can be retained in the optimized non-negative decomposition.
In the unidirectional configuration (panel II), the optimization produces no changes since the refined measures are all non-negative.
In the fully connected configurations, the optimization generally preserves the overall behavior of the refined measures, while modifying the contributions of $\textrm{T}$  and $\Upsilon$ when these terms are negative. This is particularly evident when the coupling coefficients vary in opposite directions (panel IV), where the IT term $\textrm{T}$ is negative over almost the entire parameter range and its optimized counterpart is almost zero. Changes in the UC term $\Upsilon$ are also observed, with corresponding adjustments in the EI term $\Delta$. A related behavior is observed in configuration III, where the internal-dynamics parameters vary in opposite directions. More generally, across the configurations in which $\textrm{T}$ or $\Upsilon$ exhibit pronounced variations and negative values, optimization tends to reduce these variations, often bringing the corresponding components close to zero or to constant positive values. This behavior reflects the constraints imposed on the $\Phi$ID atoms and should not be interpreted as a general requirement that IT or UC vanish.
In configurations V and VI, the original and optimized curves are comparatively similar. 
%In particular, when the coupling strength increases coherently (configuration V), the upward causation component increases, while the transfer component remains close to zero. Conversely, increasing the correlation between the driving noises (configuration VI) produces a progressive decrease in the refined measures and in upward causation, with relatively limited changes induced by optimization.

Overall, these simulations highlight two complementary aspects of the proposed framework. First, the WMS measures can be strongly affected by redundant information, potentially yielding negative values and obscuring the synergistic contributions associated with emergence and integration. PID and $\Phi$ID provide a more refined and realistic characterization by separating these contributions from redundancy. Second, the optimization procedure addresses the negative atoms that may arise in the original $\Phi$ID. Although the refined EI and II measures are often only moderately affected, optimization can substantially modify the IT and UC components, particularly when these are negative, thereby providing a non-negative decomposition that is more amenable to interpretation.

\section{Application to Physiological Time Series}
This section presents the application of the proposed framework to the physiological systems related to the short-term control of cardiovascular dynamics (variability of HP and SAP) and cardiorespiratory dynamics (variability of HP and RESP). 

\subsubsection{Subjects, experimental protocol, and time series}

The dataset used for this study involved 127 healthy young volunteers (75 females; age: 18.6 $\pm$ 3.3 years), all normotensive and with body mass index within the normal range (21.4 $\pm$ 2.2 $kg/m^2$). The study was performed in accordance with the Declaration of Helsinki and was approved by the ethical committee of the Jessenius Faculty of Medicine, Comenius University of Bratislava, Martin, Slovakia. All subjects or their legal representatives for minors signed a written informed consent to join the experimental study.

%Two bivariate systems were considered to investigate complementary aspects of short-term cardiovascular regulation. The CV system, defined by the interaction between HP and SAP, reflects the reciprocal coupling between cardiac and vascular dynamics, involving baroreflex-mediated feedback from SAP to HP and mechanical feedforward effects from HP to SAP \cite{cohen2002short}. The CR system, defined by the interaction between HP and RESP, captures the influence of respiratory activity on the cardiac rhythm, particularly through RSA \cite{toska1993respiration}.
The experimental protocol consisted of three consecutive phases: i) supine rest (REST); ii) head-up tilt (HUT), where each subject was tilted to $45 ^\circ$ for 8 min to evoke mild orthostatic stress; and iii) mental arithmetic task (MA) in the supine position for 6 min. While HUT was designed to induce orthostatic stress and the associated autonomic adjustments, MA provided a complementary condition involving mental stress.
During the protocol, the electrocardiogram (ECG; horizontal bipolar chest lead), arterial blood pressure (volume-clamp photoplethysmographic method), and respiratory volume signal (recorded via inductive plethysmography) were simultaneously acquired at a sampling rate of 1 kHz. From these signals, three time series were extracted on a beat-to-beat basis: the $n^{th}$ HP, $H_n$, was computed as the time distance between the $n^{th}$ and the $(n+1)^{th}$ R peak of the ECG through the Pan-Tompkins algorithm \cite{shaffer2017overview}; the $n^{th}$ SAP value, $S_n$, was measured as the maximum of the AP waveform inside $H_n$; the $n^{th}$ RESP value, $R_n$, was computed sampling the respiratory volume signal on the $n^{th}$ R peak of the ECG. For each subject and experimental condition, time series of 300 heartbeats were selected according with international standards of short-term variability analysis \citep{shaffer2017overview}. Before the analysis, to remove artifacts and favor the fulfillment of stationarity, the time series were high-pass filtered (IIR filter, cut-off frequency 0.0155 Hz \cite{faes2011information}) and reduced to zero mean. Stationarity of the pre-processed series was assessed both through visual inspection and by performing an Augmented Dickey–Fuller test. Full details about the experimental protocol, study group, and time series extraction are provided in \citep{javorka2017basic}.

The resulting time series were considered as realizations of the stochastic processes describing the dynamics of HP, SAP, and RESP, $H=\{H_n\}$, $S=\{S_n\}$, $R=\{R_n\}$, which were taken as representative of the activity of the CV system (series HP and SAP) of the the CR system (series HP and RESP).
The proposed framework was applied separately to the two bivariate systems, by setting $X^1=H$ and $ X^2=S$ for the CV system, and $X^1=H$ and $X^2=R$ for the CR system. Thus, the analyses focused on the HP–SAP and HP–RESP interactions, respectively, rather than considering the three processes jointly. The WMS measures of II and EI, along with their refined versions and the IT and UC measures, were derived following Sect. \ref{Methods}.

\subsubsection{Statistical and surrogate data analysis}
To assess statistically significant differences across physiological states (REST, HUT and MA), a repeated-measures ANOVA test was performed for each measure with a significance level of $5\%$. Given that the normality of within-subject differences was verified through the Kolmogorov–Smirnov test, to assess statistically significant changes between pairwise conditions (REST vs. HUT, REST vs. MA and HUT vs. MA) the parametric paired Student t-test with Bonferroni correction for multiple comparisons ($\alpha=0.05/3$) was performed.

To statistically validate the proposed measures, the method of surrogate data  \cite{schreiber2000surrogate} was employed to establish a significance level for each analyzed measure. Specifically, the statistical significance of all the analyzed measures was assessed using random-shuffling surrogates, obtained by randomly permuting the temporal order of each series, thereby eliminating any dependency between the present samples and their past. For each  non-negative measure, the procedure was repeated 100 times to obtain a surrogate distribution, the original value was compared with the 95$^{th}$ percentile of this distribution, and original values above this threshold were considered as statistically significant. When applied to measures that can assume negative values, a two-tailed implementation of the test was performed by comparing the original measure with the 2.5$^{th}$ and 97.5$^{th}$ percentiles of the surrogate distribution.

\subsubsection{Results}
\begin{figure}
    \centering
    \includegraphics[width=\linewidth]{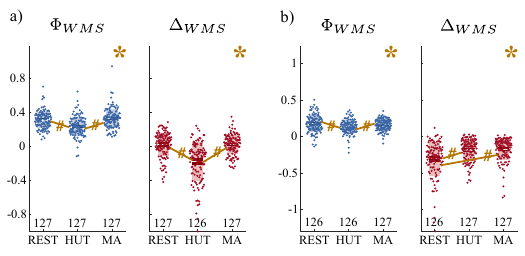}
    \caption{Boxplot distributions and individual values of Whole-minus-sum (WMS) measures of integration and emergence respectively for CV (panel a) and CR (panel b) dynamics.
    $*p < 0.05$, ANOVA; $\#p < 0.05/3$ paired t-test. Values below each distribution indicate the number of subjects (out of 127) for which the measure was deemed as statistically significant according to surrogate data analysis.}
    \label{fig_appl1}
\end{figure}

\begin{figure}
    \centering
    \includegraphics[width=\linewidth]{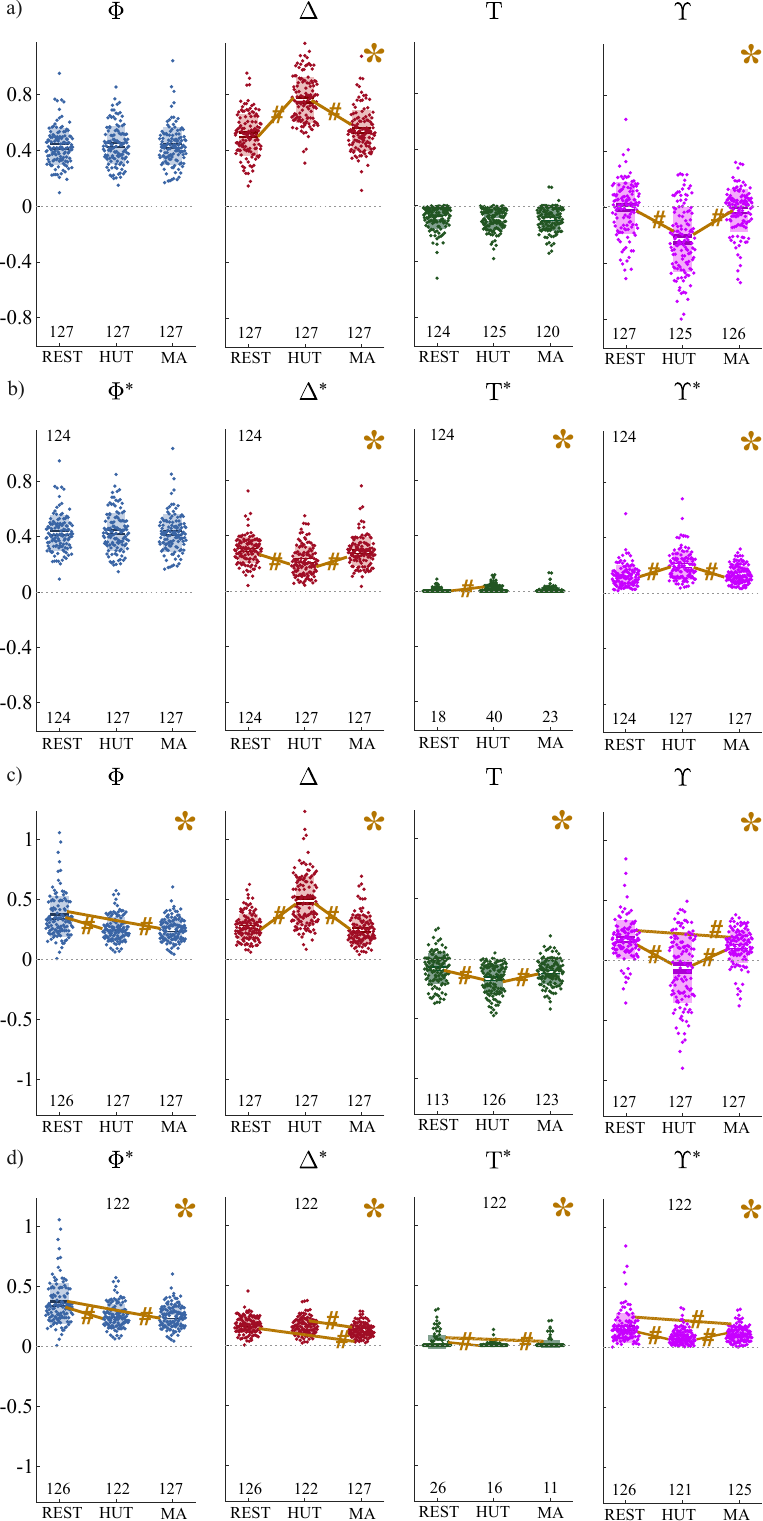}
    \caption{Boxplot distributions and individual values of refined measures of integration $\Phi$ and emergence $\Delta$, transfer \textrm{T} and upward causation $\Upsilon$ for the original definitions and after the optimization procedure respectively for CV (panels a,b) and CR (panels c,d) dynamics.
    $*p < 0.05$, ANOVA; $\#p < 0.05/3$ paired t-test. Values below each distribution indicate the number of subjects (out of 127) for which the measure was deemed as statistically significant according to surrogate data analysis. In panels c and d, values above distribution indicate the the number of subjects (out of 127), for which the optimization procedure is solvable according to Farka's Lemma, reported only when this number is less than 127.}
    \label{fig_appl2}
\end{figure}

Figure \ref{fig_appl1} reports the WMS measures of integrated and emergent information for CV (Fig. \ref{fig_appl1}a) and CR (Fig. \ref{fig_appl1}b) dynamics across experimental conditions. Figure \ref{fig_appl2} shows the refined measures $\Phi$, $\Delta$, $\textrm{T}$, and $\Upsilon$, for CV (Fig. \ref{fig_appl2}a,b) and CR (Fig. \ref{fig_appl2}c,d) dynamics, before (panels a,c) and after (panels b,d) the optimization enforcing non-negative $\Phi$ID atoms. The number of subjects (out of 127) for whom each measure was statistically significant according to surrogate data analysis is reported below the distributions in Figs. \ref{fig_appl1} and \ref{fig_appl2}.  Most measures were significant in the large majority of subjects, with a marked decrease for $\textrm{T}$ after optimization. The numbers above the distributions in Fig. \ref{fig_appl2}b,d indicate the number of subjects for whom the optimization problem was feasible, which was 127 in nearly all cases.

For CV dynamics (Fig. \ref{fig_appl1}a), both $\Phi_{\mathrm{WMS}}$ and $\Delta_{\mathrm{WMS}}$ decreased significantly from REST to HUT and increased from HUT to MA. In contrast, considering the revised measures reported in Fig. \ref{fig_appl2}a, the refined integration measure $\Phi$ did not exhibit significant differences across conditions, while the refined emergence measure $\Delta$ showed significant modulation, increasing from REST to HUT and decreasing from HUT to MA, thus exhibiting an opposite trend to $\Delta_{\mathrm{WMS}}$ during orthostatic stress.
For CR dynamics (Fig. \ref{fig_appl1}b and Fig. \ref{fig_appl2}c), all measures of integration and emergence exhibited significant modulation across conditions. Both $\Phi_{\mathrm{WMS}}$ and $\Phi$ decreased from REST to HUT, but subsequently diverged, with $\Phi_{\mathrm{WMS}}$ increasing from HUT to MA and $\Phi$ showing a further decrease. Both $\Delta_{\mathrm{WMS}}$ and $\Delta$ increased from REST to HUT. However, $\Delta_{\mathrm{WMS}}$ remained significantly higher during MA than REST, whereas $\Delta$ decreased from HUT to MA, with no significant difference between REST and MA.

Figure \ref{fig_appl2} further shows the components of the relationship linking $\Phi$ and $\Delta$. For CV dynamics (Fig. \ref{fig_appl2}a), $\textrm{T}$ did not exhibit significant modulation, whereas $\Upsilon$ decreased from REST to HUT and increased from HUT to MA. For CR dynamics (Fig. \ref{fig_appl2}c), both $\textrm{T}$ and $\Upsilon$ decreased from REST to HUT and increased from HUT to MA, with $\Upsilon$ also exhibiting an overall decrease from REST to MA. Negative values of $\textrm{T}$ and $\Upsilon$ were observed in several subjects across conditions.
Following optimization (Fig. \ref{fig_appl2}b,d), all components were non-negative. For CV dynamics, $\Delta$ and $\Upsilon$ exhibited opposite modulations during HUT compared with their original formulations, decreasing and increasing, respectively. For CR dynamics, the increase in $\Delta$ during HUT observed before optimization was no longer significant.
The changes observed following optimization are consistent with the physiologically inspired simulation (Supplementary Material); in particular, the disappearance of the HUT-related increase in $\Delta$ for CR dynamics is consistent with the simulation result in which optimized EI became null (Fig. S2).
% , in which optimization reduced the influence of common-driver effects on the measures associated with direct interactions. In .
Overall, our findings indicate that imposing non-negativity on all $\Phi$ID atoms can substantially alter the modulation of the derived measures, including the statistical differences observed across experimental conditions.

\subsubsection{Discussion}
The application of the proposed framework highlights how physiological stress modulates the informational organization of CV and CR dynamics, and how accounting for redundancy and imposing non-negativity on $\Phi$ID atoms can substantially affect the interpretation of these changes. In both systems, the refined and WMS measures do not necessarily capture the same modulations, emphasizing the importance of distinguishing the informational contributions underlying collective dynamics.

For CV interactions, the decrease in the WMS measures of integration and emergence during HUT is consistent with a recent work \cite{franzone2026dissecting} in which the same dataset was investigated using WMS integrated information and causal density (CD). In that study, CD remained largely unchanged during postural stress, despite the reduction in WMS integration, a discrepancy attributed to the opposite modulation of its two transfer entropy components: an increase in SAP-to-HP transfer, associated with baroreflex feedback activation \cite{cooke1999human}, and a decrease in HP-to-SAP transfer, consistent with a weakening of mechanical feedforward effects \cite{cohen2002short}. Increased information storage and redundancy were also suggested to contribute to the observed changes in WMS integration. In the present study, refined integration $\Phi$ likewise remained unchanged across conditions, although $\Phi$ and CD quantify different aspects of system dynamics. This similarity suggests that accounting for redundant information may help explain why WMS integration and CD exhibit different behavior during postural stress, and may suggest how refined $\Phi$ measures better adhere to the concept of integration investigated by other information-theoretic measures.

The refined emergence measure $\Delta$, however, increased during HUT, in contrast with the decrease observed for $\Delta_{\mathrm{WMS}}$, suggesting that the WMS formulation may conceal changes in synergistic information when redundancy is not explicitly accounted for.
This results agrees both with previous works documenting the prevalence of redundancy over synergy in CV interactions, especially during postural stress \cite{porta2017quantifying,javorka2018towards}, and with more recent findings indicating the increase of both synergy and redundancy induced by postural stress \cite{faes2025predictive}, which can be thus interpreted as a marker of sympathetic activation \cite{cohen2002short}. 
%This modulation was reversed following optimization, with $\Delta$ decreasing during HUT.
Thus, although refined integration remained unchanged, the informational contributions underlying CV dynamics were modulated by orthostatic stress, and the interpretation of emergence was strongly dependent on the decomposition adopted. These findings are compatible with a reorganization of the information associated with the closed-loop interaction between HP and SAP, involving both baroreflex feedback and mechanical feedforward effects \cite{cooke1999human,nollo2005exploring}, although the present measures cannot isolate their individual contributions.

For CR interactions, the decrease in WMS integration during HUT repliates the findings of \cite{franzone2026dissecting}, where also a reduction in CD during orthostatic stress followed by a partial recovery during MA as reported. These changes were associated with sympathetic predominance and attenuation of respiratory sinus arrhythmia (RSA), reflecting altered respiratory influences on HP \cite{cooke1999human,krohova2019multiscale}. Increased information storage during HUT was also interpreted in terms of enhanced predictability and redundancy, potentially related to changes in respiratory complexity, including breathing rate and tidal volume \cite{pinto2024testing}. In the present study, refined integration $\Phi$ decreased progressively across conditions, in contrast with the increase in $\Phi_{\mathrm{WMS}}$ from HUT to MA, indicating that the two formulations capture different aspects of the informational organization of CR dynamics.

The refined emergence measure $\Delta$ increased during HUT, but this modulation was no longer observed after optimization. A similar effect was observed in the physiologically inspired simulation, where optimized emergence for CR interactions became exactly zero, suggesting that positive emergence in the original decomposition is not necessarily retained when non-negativity is imposed on all $\Phi$ID atoms. The modulation of transfer and upward causation further indicates that multiple informational contributions are affected by physiological stress, although these changes should not be interpreted as isolated physiological mechanisms. Overall, the observed modulation of CR dynamics may reflect the complex interplay between respiratory influences on HP, primarily mediated by RSA, and reciprocal cardiovascular influences on respiratory dynamics \cite{elstad2018cardiorespiratory,cairo2024characterization}. Vagal withdrawal and changes in breathing pattern may contribute to this reorganization, but the present measures cannot identify the contribution of individual mechanisms. These findings therefore highlight how the informational organization of physiological interactions may change in response to stress, and how its interpretation depends on the decomposition adopted.

\section{Conclusions}

This study develops a unified information-theoretic framework to investigate integration and emergence in dynamical systems, clarifying the relationships between their whole-minus-sum (WMS) formulations and the refined measures obtained through PID and $\Phi$ID. The theoretical analysis and simulations demonstrate that WMS measures can be substantially affected by redundant information, which may obscure the contributions associated with collective dynamics and even lead to negative values despite the presence of emergent or integrated behavior. By explicitly disentangling redundant and synergistic contributions, PID and $\Phi$ID provide refined measures of emergent and integrated information, respectively, that preserve their non-negativity and allow a more detailed interpretation of the informational organization of interacting systems. Furthermore, we highlight a relationship between the refined measures of integration and emergence, expressing $\Phi$ as the sum of $\Delta$, transfer $\textrm{T}$, and upward causation $\Upsilon$. This decomposition reveals that EI represents a specific contribution to II, which also encompasses distinct informational contributions associated with IT and UC, thereby providing a more comprehensive characterization of collective dynamical behavior.

Building on this framework, we further introduce a constrained optimization procedure that enforces non-negativity of all $\Phi$ID atoms while preserving the prescribed consistency relations of the decomposition. This provides a complementary formulation in which integration is expressed as the sum of non-negative contributions, establishing emergence as a sufficient condition for integration, while allowing integration to arise without emergence. The theoretical simulations demonstrate how the refined measures characterize the effects of internal dynamics, causal interactions, and correlated external inputs.%, while the physiologically inspired simulation highlights their dependence on the mechanisms governing the underlying system.
The optimization further improves the interpretability of the decomposition by eliminating negative atoms and, in some configurations, reducing the influence of common drivers on the measures associated with direct interactions. Nevertheless, the redistribution of information imposed by the optimization can substantially affect the resulting measures, particularly emergence, indicating that the refined and optimized decompositions provide complementary perspectives rather than interchangeable formulations. Accordingly, the choice between the two approaches should depend on the methodological objective: the refined measures offer a primary framework for disentangling non-negative measures of emergent or integrated information from the predictive information of a dynamic system; the optimized decomposition is particularly suited to applications where integrated and emergent information are compared within a fully non-negative representation of the underlying information atoms.

The application to cardiovascular and cardiorespiratory systems further demonstrates the relevance of disentangling the informational contributions underlying integration and emergence when investigating physiological dynamics across different states. The results indicate that orthostatic and mental stress do not induce a uniform modulation of collective dynamics, but rather affect their informational organization in a system-dependent manner. In particular, II remained largely unchanged in CV dynamics, whereas it progressively decreased in CR dynamics, highlighting distinct responses of the two systems to physiological stress, related to sympatho-vagal mechanisms. At the same time, the modulation of EI and of the other informational contributions was not always consistent across the original and optimized decompositions, emphasizing the importance of considering the methodological properties of the measures when interpreting their physiological changes. These findings suggest that physiological adaptation may involve a reorganization of distinct informational contributions associated with autonomic regulation, baroreflex feedback, mechanical cardiovascular interactions, and respiratory influences on heart period.%, although the present measures do not allow these mechanisms to be individually identified.

Overall, the proposed framework provides a general perspective for studying integration and emergence in complex dynamical systems, connecting aggregate measures of collective behavior with their underlying informational contributions and offering alternative decompositions depending on the desired interpretability properties. Its application to physiological networks illustrates the potential of this approach to investigate how collective dynamics are organized and modulated across different functional states. Future developments should extend the framework to larger multivariate systems, explore alternative redundancy definitions and optimization criteria, and relax the assumptions of linearity and Gaussianity underlying the present computational implementation. Such extensions may further enhance the applicability of non-negative information decomposition to the investigation of collective behavior and emergent properties in complex biological and other dynamical systems.

%\title{Supplementary Material}
%\begin{center}
%    {\LARGE \textbf{Supplementary Material}}
%\end{center}
\renewcommand{\thefigure}{S\arabic{figure}}
\renewcommand{\thesection}{S\arabic{section}}
\setcounter{figure}{0}
\setcounter{section}{0}
%\begin{document}
\section{Supplementary Material}

\subsection{Implication of the non-negativity correction on the $\Phi$ID axioms}
The double-redundancy function $I_\cap^{\alpha \rightarrow \beta}$ underlying the $\Phi$ID framework is required to satisfy two axioms, namely \textit{compatibility} and \textit{subset equality} \cite{mediano2025toward}.

\textit{Axiom 1 (compatibility)} states that if $\alpha = {\alpha_1, \dots, \alpha_J} \in \mathcal{A}$ and $\beta = {\beta_1, \dots, \beta_K} \in \mathcal{A}$, with $\alpha_j, \beta_k$ non-empty subsets of $\{1, \dots, N\}$, the double-redundancy reduces to a single-target PID redundancy function $\mathrm{Red}(\cdot)$ or to a MI in the following special cases:
\begin{equation}
I_\cap^{\alpha \rightarrow \beta} =
\begin{cases}
\mathrm{Red}\left(X_{<n}^{\alpha_1}, \dots, X_{<n}^{\alpha_J}; X_n^{\beta_1}\right) & \text{if } K = 1, \\
\mathrm{Red}\left(X_n^{\beta_1}, \dots, X_n^{\beta_K};X_{<n}^{\alpha_1}\right) & \text{if } J = 1, \\
I\left(X_{<n}^{\alpha_1}; X_n^{\beta_1}\right) & \text{if } J = K = 1,
\end{cases}
\label{eq:app_ax1}
\end{equation}
Under the proposed optimization procedure, the corrected atoms are given by $I_\delta^* = I_\delta + Md$ (Eqs. (\ref{eq15}, \ref{eq:optimization})). Denoting by $(Md)^{\alpha \rightarrow \beta}$ the component of the perturbation vector $\epsilon = Md$ associated with node $\alpha \rightarrow \beta \in \mathcal{A} \times \mathcal{A}$, and substituting $I_\delta^*$ into the Moebius relation (\ref{MobEQ}), the reconstructed corrected redundancies can be expressed as:
\begin{equation}
I_\cap^{\alpha \rightarrow \beta*}
= \sum_{\alpha' \rightarrow \beta' \preceq \alpha \rightarrow \beta} I_\delta^{\alpha' \rightarrow \beta' } +
\sum_{\alpha' \rightarrow \beta' \preceq \alpha \rightarrow \beta} (Md)^{\alpha' \rightarrow \beta'}.
\label{eq:app_rec}
\end{equation}
By construction of the linear constraints (\ref{eq16}), the cumulative perturbation $\sum_{\alpha' \rightarrow \beta' \preceq \alpha \rightarrow \beta} (Md)^{\alpha' \rightarrow \beta'}$ vanishes for all of the ten constrained nodes, namely the nine nodes satisfying $J = K = 1$ (for which $I_\cap^{\alpha \rightarrow \beta} = I(X_{<n}^{\alpha_1}; X_n^{\beta_1})$) and the bottom node $\{1\}\{2\} \rightarrow \{1\}\{2\}$. Consequently, the mutual information branch ($J = K = 1$) of Axiom 1 is strictly preserved, ensuring the invariance of the WMS measures and of $\Phi$. Conversely, for the six unconstrained nodes corresponding to $K = 1, J > 1$ and $J = 1, K > 1$, the cumulative perturbation in Eq.~\eqref{eq:app_rec} is generally non-zero whenever negative atoms occur in the original decomposition. Thus, compatibility with the single-target redundancy function does not hold in general after clamping. Moreover, because the optimal vector $d$ is determined globally over all sixteen atoms, the perturbed redundancies $I_\cap^{\alpha \rightarrow \beta*}$ depend on the full joint distribution of $(X_n, X_{<n})$ and therefore cannot in general be recovered from an alternative standalone single-target PID redundancy function $\mathrm{Red}(\cdot)$. In this sense, the optimization preserves mutual information compatibility while relaxing single-target PID compatibility (and, accordingly, the ``15-for-free'' uniqueness property \cite{mediano2025toward}).

\textit{Axiom 2 (subset equality)} states that if $\alpha = \{\alpha_1, \dots, \alpha_J\}$, $\beta = \{\beta_1, \dots, \beta_K\}$, and $\alpha' = \{\alpha_1, \dots, \alpha_J, \alpha_{J+1}\}$, then
\begin{equation}
I_\cap^{\alpha' \rightarrow \beta} = I_\cap^{\alpha \rightarrow \beta},
\qquad \text{if } \alpha_J \subseteq \alpha_{J+1},
\label{eq:app_ax2}
\end{equation}
with an analogous condition $I_\cap^{\alpha \rightarrow \beta'} = I_\cap^{\alpha \rightarrow \beta}$ holding for $\beta' = {\beta_1, \dots, \beta_K, \beta_{K+1}}$ whenever $\beta_K \subseteq \beta_{K+1}$. 
This axiom partitions the space of all non-empty collections of variable subsets into equivalence classes, each admitting a unique minimal representative that is an antichain in $\mathcal{A}$ \cite{williams2010nonnegative},\cite{mediano2025toward}. Because the corrected redundancies $I_\cap^{\alpha \rightarrow \beta*}$ in Eq.~\eqref{eq:app_rec} are defined directly on the sixteen antichain nodes of $\mathcal{A} \times \mathcal{A}$, extending $I_\cap^*$ canonically to any non-antichain collection $\alpha' \rightarrow \beta'$ by assigning it the value of its unique antichain reduction $\alpha \rightarrow \beta \in \mathcal{A} \times \mathcal{A}$ (i.e., $I_\cap^{\alpha' \rightarrow \beta'*} := I_\cap^{\alpha \rightarrow \beta*}$) ensures that Axiom 2 is satisfied by construction.

%%%%%%%%%%%%%%%%%%%%%%%%%%%%%%%%%%%

\subsection{Physiologically-based simulation}

\begin{figure}
    \centering
    \includegraphics[width=\linewidth]{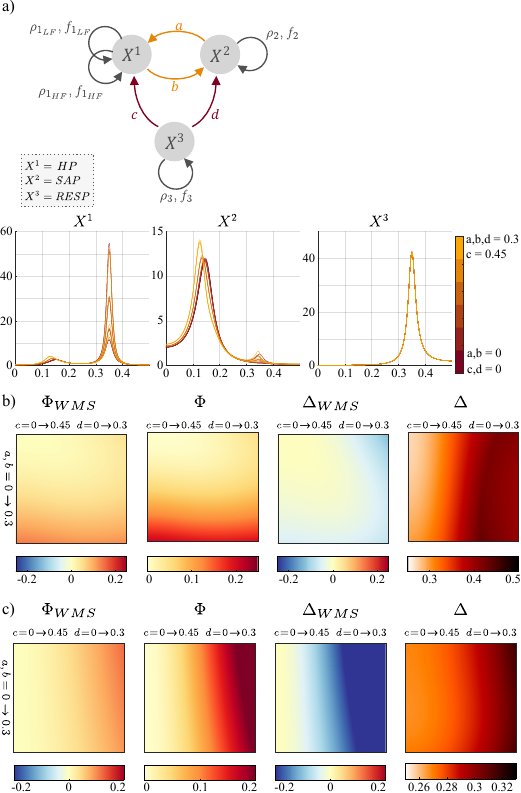}
    \caption{(a) Schematic of the self-dependencies and causal interactions in simulated system composed of three interacting processes $\{X^1,X^2,X^3\}$ reproducing the dynamics of HP, SAP and RESP, and their power spectral densities. (b-c) Whole-minus-sum (WMS) and refined measures of integration and emergence respectively for CV dynamics (processes $\{X^1,X^2\}$, b) and CR dynamics  (processes $\{X^1,X^3\}$, c).}
    \label{fig_simu2.1}
\end{figure}

This section describes the realistic simulation designed to investigate the applicability of the framework to physiologically relevant dynamics.   
For this simulation, we consider a trivariate process specifically designed to reproduce the dynamics of HP, SAP and RESP, and their interactions in resting conditions \cite{faes2011information} (Fig. \ref{fig_simu2.1}a). The autonomous dynamics of the three processes are set to generate oscillations at frequencies typical of cardiac, vascular, and respiratory activity. This is achieved placing pairs of complex-conjugated poles, of modulus $\rho$ and phase $2\pi f$, in the complex plane representation of the processes. Specifically, the autonomous dynamics of $X^1$ (HP) are set by placing a pair of poles in both the low-frequency (LF) and high-frequency (HF) bands ($\rho_{1_{LF}}=0.8$, $f_{1_{LF}}=0.15$, $\rho_{1_{HF}}=0.9$, $f_{1_{HF}}=0.35$); those of $X^2$ (SAP) by placing a pair of poles in the LF band ($\rho_2=0.8$, $f_2=0.15$); and those of $X^3$ (RESP) by placing a pair of poles in the HF band ($\rho_3=0.9$, $f_3=0.35$), as reported in Fig. \ref{fig_simu2.1}a. Causal interactions are set from $X^1$ to $X^2$ and from $X^2$ to $X^1$ at lag 1, with strength modulated by $a$ and $b$, while causal interactions from $X^3$ to $X^1$ and $X^2$ are set at lag 2, with strength modulated by $c$ and $d$. The parameters $a$, $b$, $c$, and $d$ are varied in the range $[0,0.3]$, thus allowing a progressive strengthening of the causal interactions among the three processes.

\begin{figure}[t!]
    \includegraphics[width=\linewidth]{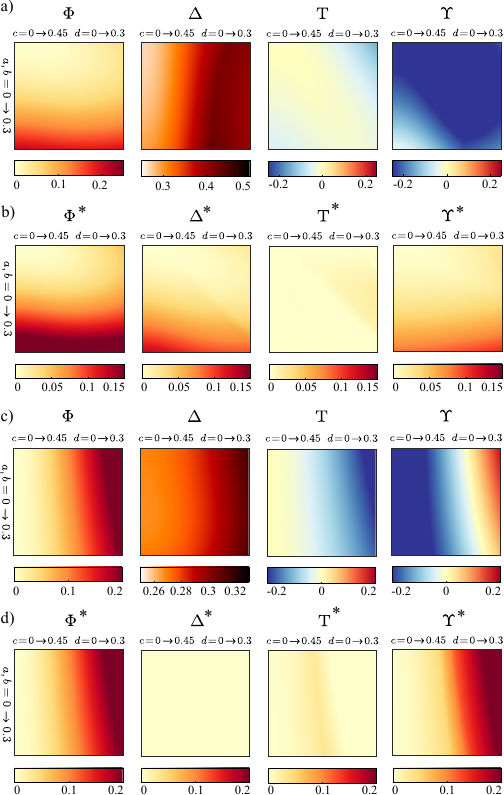}
    \caption{Refined measures of integration $\Phi$ and emergence $\Delta$, transfer \textrm{T} and upward causation $\Upsilon$ computed before (panels a,c) and after (panels b,d) the optimization procedure making all $\Phi$ID atoms non-negative, respectively for CV dynamics (a,b) and CR dynamics  (c,d).}
    \label{fig_simu2.2}
\end{figure}

This simulation structure is chosen to reproduce physiologically relevant dynamics and interactions: CV regulation encompasses reciprocal interactions between HP and SAP, including the baroreflex feedback (direction SAP$\to$HP) and the mechanical feed-forward (direction HP$\to$SAP) \citep{cohen2002short,mullen1997system}; CR interactions encompassing the common-driver influence of RESP on HP, known as respiratory sinus arrhythmia (RSA), and on SAP through changes in intrathoracic pressure  and cardiac output\cite{toska1993respiration} \cite{triedman1994blood}. %Thus, while CV dynamics are characterized by reciprocal interactions between HP and SAP, RESP acts as a common driver of both processes, introducing additional dependencies in the network.
The resulting power spectral densities of RR, SAP and RESP are reported in Fig. \ref{fig_simu2.1}a, showing how the typical spectral profiles of the three series are reproduced across different values of the simulation parameters.

The analysis was performed by first extracting the dynamics of the bivariate processes $\{X^1,X^2\}$ and $\{X^1,X^3\}$ from the overall AR model described above and depicted in Fig. \ref{fig_simu2.1}a. This step, based on the derivation of submodels performed as described in Sect. \ref{VAR_EMEINT} of the main paper, allowed the analysis of the multivariate system at the pairwise level, investigating respectively CV and CR interactions, while preserving the contribution of the remaining elements of the network to the estimated interactions.
%Starting from the whole network, the causal interactions between $X^1$ and $X^2$ as well as between $X^1$ and $X^3$, simulating respectively CV and CR dynamics, were characterized. In particular, following the parametric estimation strategy, starting from the trivariate system, identified by a vector autoregressive model (VAR) providing a global representation of the overall multivariate process, the pairwise interactions relevant to the subset of processes $\{X^1,X^2\}$ and $\{X^1,X^3\}$ are characterized using submodels, respectively containing the parameters relevant only to CV and to CR interactions, obtained following a procedure similar to that described in Sect. \ref{VAR_EMEINT}. 
Results are reported in Fig. \ref{fig_simu2.1}b,c, showing the WMS and refined measures of II and EI for CV and CR dynamics, and in Fig. \ref{fig_simu2.2}, reporting the refined measures before and after the optimization procedure and highlighting their relationship with the transfer and upward causation terms.

The analysis of CV dynamics (Fig. \ref{fig_simu2.1}b) shows that the WMS integration measure $\Phi_{\textrm{WMS}}$ increases with the direct coupling parameters $a$ and $b$, whereas for CR dynamics (Fig. \ref{fig_simu2.1}c) the same behavior is primarily driven by the parameters $c$ and $d$. A qualitatively identical trend is observed for the refined integration measure $\Phi$; moreover, $\Phi$ systematically assumes larger values than $\Phi_{\textrm{WMS}}$, in agreement with the correction adopted when adding back the redundant contribution.
A similar modulation with the coupling coefficient occurs for the EI measure, although the underlying mechanisms differ between the two configurations. The WMS emergence measure $\Delta_{\textrm{WMS}}$  takes increasingly negative values at increasing the coupling parameters (Fig. \ref{fig_simu2.1}b,c), indicating that redundant information dominates over synergistic information progressively more and more as interactions become stronger.
%We recall that, as illustrated by the $\Phi$ID lattice (\textcolor{red}{Fig. XX}), negative values of $\Delta_{\textrm{WMS}}$ do not indicate an absence of emergent dynamics, but rather reflect the prevalence of redundant over synergistic information in the original WMS formulation.
For CV dynamics, both WMS and refined EI measures are influenced by the direct coupling parameters ($a$ and $b$) and by the indirect coupling parameters ($c$ and $d$). This behavior can be attributed to the role of $X^3$ (RESP) as a common driver affecting both $X^1$ (HP) and $X^2$ (SAP), thereby introducing additional shared dependencies that contribute to the emergent dynamics. In contrast, for CR dynamics, emergence is predominantly governed by the parameters $c$ and $d$, since no analogous common-driver effect originates from $X^2$ (SAP). The same behavior, although with negative values in the original formulation, is also exhibited by the transfer and upward causation contributions, reported for CV and CR dynamics, respectively, in Fig. \ref{fig_simu2.2}b and \ref{fig_simu2.2}c.

When the optimization procedure proposed to correct negative information atoms is applied, consistent trends are obtained for almost all measures, as reported in Fig. \ref{fig_simu2.2}, for CV and CR dynamics. All measures are directly modulated by the corresponding coupling parameters, i.e., $a$ and $b$ for CV and $c$ and $d$ for CR, confirming their monotonic dependence on coupling strength. Moreover, no negative values are reported for the optimized measures. Importantly, the behavior of refined II and EI is preserved in almost all cases.
The only exception is the emergence measure $\Delta$ in CR interactions (Fig. \ref{fig_simu2.2}d), which becomes exactly zero after optimization. Notably, this result is associated with the presence of negative values in either $\textrm{T}$ or $\Upsilon$ in the original decomposition (Fig. \ref{fig_simu2.2}c). A similar behavior was observed in the first simulation for the independent configuration, where positive $\Delta$ was balanced by a negative $\Upsilon$ term, and all components became null after optimization. These findings suggest that, in some configurations, positive values of emergence in the original $\Phi$ID decomposition may arise in association with negative transfer or upward causation contributions, rather than representing an emergent contribution that can be retained in a decomposition with non-negative atoms. The optimization procedure can therefore substantially modify the interpretation of EI, in some cases reducing it to zero while restoring non-negativity of the underlying decomposition.

%%%% rehape conlcusions here below

%The simulation results consistently show that system integration increases with the coupling strength between the constituent processes. This finding is expected, as stronger coupling enhances the exchange of information and the mutual dependence among system components, thereby promoting more coordinated collective dynamics. 

Overall, this realistic simulation confirms that the proposed framework captures the modulation of integrated and emergent information by physiologically relevant interactions. It also shows that the WMS emergence measure may be dominated by redundancy, yielding negative values despite the presence of collective dynamics. The PID- and $\Phi$ID-based refinements provide a more informative characterization of these contributions, while the optimization procedure removes negative atoms and preserves most of the trends in the refined measures, with a notable effect on CR emergence. Importantly, the optimization may substantially affect the estimated emergence, even reducing it to zero when positive emergence in the original decomposition is balanced by negative transfer or upward causation contributions.

%\end{document}

\bibliographystyle{ieeetr}
\bibliography{biblio}

\end{document}